\documentclass[journal=jacsat,manuscript=article]{achemso}
\SectionNumbersOn
\usepackage[version=3]{mhchem} % Formula subscripts using \ce{}
\usepackage[utf8]{inputenc}
\usepackage[T1]{fontenc}
\usepackage{lineno}
\usepackage{amsmath}
\usepackage{subcaption}
\usepackage{graphicx}
\usepackage{mhchem}
\usepackage{siunitx}
\usepackage{hyperref}
\usepackage{chemformula} 
\usepackage{braket}
\usepackage{booktabs}
\usepackage{threeparttable}

\newcommand{\ie}[0]{\textit{i.e.}, }
\newcommand{\eg}[0]{\textit{e.g.}, }

\author{Mathias Hilfiker}
\affiliation[Unknown University]
{Department of Physics and Materials Science, University of Luxembourg, L-1511 Luxembourg City, Luxembourg.}
\alsoaffiliation[BigPharma]
{Molecular AI, Discovery Sciences, R\&D, AstraZeneca, Gothenburg, Sweden}

\author{Ola Engkvist}
\affiliation[BigPharma]
{Molecular AI, Discovery Sciences, R\&D, AstraZeneca, Gothenburg, Sweden}
\alsoaffiliation[chalmers]
{Department of Computer Science and Engineering, Chalmers University of Technology and University of Gothenburg, Gothenburg, Sweden}

\author{Alexandre Tkatchenko}
\affiliation[Unknown University]
{Department of Physics and Materials Science, University of Luxembourg, L-1511 Luxembourg City, Luxembourg.}

\author{Marco Kl\"ahn}
\email{marco.klahn@astrazeneca.com}
\affiliation[BigPharma]
{Molecular AI, Discovery Sciences, R\&D, AstraZeneca, Gothenburg, Sweden}

\title[An \textsf{achemso} demo]
  {Environment-Aware Partial Charges for Relative Binding Free Energy Calculations}

\abbreviations{IR,NMR,UV}

\begin{document}

\begin{abstract}

An environment-aware charge assignment method, XP-ESP, is proposed to improve binding affinity ranking in congeneric series of small molecules binding to protein targets, which is suitable to derive relative binding free energies with alchemical transformations. Involved simulations are known to be sensitive to ligand charge assignment, yet improving electrostatic parameterization has not consistently improved predictions. We introduce a charge prediction model that has been trained on the Aquamarine dataset with QM-optimized drug-like molecules with conformations derived from an aqueous environment and using atomic embedding features. The method is applied to 14 ligand series, each binding to a different target, with 293 complexes in total. Binding affinity ranking is compared with the commonly used semi-empirical charge assignment method AM1-BCC. For five series a significant ranking improvement is observed,  for four series a comparable performance was obtained, whereas for the remaining five systems ligand ranking power declined. A straightforward criterion based on ligand electron properties and bind pocket composition is presented that allows to determine \textit{a priori} which charge set is most beneficial for which series. Overall, the results suggest that XP-ESP charges are complementary to AM1-BCC charges and can be used to improve affinity ranking of various series with negligible additional computational cost.

\end{abstract}

\section{Introduction}
Computational methods are routinely used in early drug discovery to accelerate the iterative design-make-test-analyze (DMTA) process that is commonly applied to identify new molecule scaffolds and to optimize molecules towards a desired property profile~\cite{sadybekov2023computational, sliwoski2014computational}.
These methods can be employed to optimize a broad spectrum of properties, including for instance drug toxicity, solubility, synthesizability and the binding affinity of a drug candidate for its target protein. The crucial prediction of binding affinities remains a challenging problem to predict reliably and with computational efficiency as it requires sampling of a large conformational space of the ligand inside the complex and in solution to account for enthalpic and entropic contributions.

Binding affinities are commonly quantified using a binding constant, $K_{d}$, which is the ratio of the concentrations of the unbound species to the bound complex at equilibrium. They are measured in binding assays directly or indirectly in functional assays that typically report IC50 - values, i.e. the ligand concentration required to reduce the biological activity of the protein by 50\%, which can be often converted into $K_{d}$ approximately.
The binding constants can, in turn, be directly related to the change in Gibbs free energy upon binding, commonly referred to as the binding free energy (BFE). Free energies can be expressed in terms of partition functions, making them amenable to \textit{in silico} estimation through atomistic simulations~\cite{mey2020best}. 
The specific route to BFE estimation, however, depends on the number of compounds at hand. Computationally less demanding docking methods are commonly employed in virtual screening of large molecule libraries that typically contain millions of molecules or more, in the hit finding phase~\cite{sliwoski2014computational, sadybekov2023computational}. These methods predict preferred binding poses of a ligand within a target protein's binding site by exploring possible ligand conformations and orientations and evaluating their interactions through empirical scoring functions.
Computationally more expensive molecular simulations at the two end states--bounded and unbounded ligand--can also be used to rank up to a few thousands candidates. These simulations traditionally rely on molecular mechanical (MM) classical force fields (FF)~\cite{limongelli2020ligand, wang2019end}, although the SO3LR~\cite{frank2024euclidean, kabylda2025molecular} machine learning force field (ML-FF) has recently been shown to deliver significantly more accurate rankings~\cite{agha2026explainable}. 
When the most promising candidates have been short-listed--typically after applying the previous techniques in sequence--more expensive (and accurate) tools can be employed. Among these, alchemical transformations evaluated with free energy perturbation (FEP) methods or thermodynamic integration are the \textit{de facto} gold-standard, derived for instance with the software FEP+,~\cite{wang2019protein} providing a reference method that results from new developed approaches are typically compared with.

It is common practice to compute the change in binding free energy between two similar ligands (relative binding free energies--RBFEs), rather than absolute BFEs (ABFEs). ABFE calculations involve a transition from the apo-structure of the protein where the binding pocket is empty to a typically substantially different holo-structure when the ligand is present. This, together with the additional requirement to use restraints to keep the ligand in place, leads to longer simulation times and less reliable results~\cite{mey2020best}.

It has been reported that for various ligand series, deriving BFE as RBFE using FEP methods, chemical accuracy within 1 kcal/mol was achievable~\cite{king2021recent, cournia2017relative}.
Despite its overall success and routine use in industry and academia alike, several issues caused by different underlying failure modes remain~\cite{ross2023maximal, ghidini2025free}.
The three most common problems leading to inaccurate BFE predictions are due to inadequate sampling of relevant conformations, convergence problems caused by insufficiently overlapping conformations at different points during alchemical transformations, and by inaccuracies inherent to the used MM force fields. For the latter, one of the main limitations is that electrostatic interactions are described through static point charges that do not take into account the dynamic environment that induces charge polarization and charge transfer between ligand and environment~\cite{harder2016opls3, sun2022assessing, king2021estimating}.
Polarizable force fields and charge equilibration have been introduced to address this limitation~\cite{lopes2009molecular, nawrocki2022protein}.
However, these methods have not been widely adopted for BFE calculations with FEP because of the involved additional complexity in computation and parameterizations for a reliable performance of alchemical transformations.

Given a congeneric series of ligands, a transformation network is generated to avoid computing all possible pairwise transformations in the series. In such graph, nodes are occupied by the molecules in the series, and each edge describes a transformation between two molecules. The network is designed to connect similar molecules, with similarity measured with appropriate scores, \eg LOMAP score~\cite{liu2013lead}. Once all RBFEs are computed, the corresponding BFEs can be reconstructed through maximum likelihood estimation. 
Despite these simplifications in RBFE, the computational cost to derive BFE of an entire ligand series remains substantial due to the amount of simulations that is required for each edge in the transformation network. Alchemical transformations, in fact, employ molecular dynamics (MD) simulations at several intermediate \textit{alchemical} states, typically 10-15, designed to interpolate between the physical end-states, i.e. the two bonded ligands. Each state requires to be sampled for a sufficient amount of simulation time, typically 5-10 ns for equilibrium transformations in the binding pocket. Evaluation of these transformations need to be carried out in the protein environment and in water. Although recent studies have been aimed at applying ML-FFs to this task~\cite{sabanés2025quantumbind, farr2026evaluating}, the computational efficiency of classical FFs makes them the default choice for RBFE calculations. 

The need for efficiency means that any method aimed at increasing the accuracy of BFE calculations is constrained by the requirement of not adding significant computational burden to already expensive procedures. In a recent study~\cite{hilfiker26} we showed that increasing the accuracy of atomic charges used in FF parametrization can significantly improve hydration free energies (HFEs) estimates of small, neutral drug-like molecules. To this end, we compared the traditional, semi-empirical AM1-BCC charge assignment~\cite{jakalian2000fast, jakalian2002fast} with electrostatic potential (ESP) charges derived from high-level quantum mechanical (QM) calculations. By training an XGBoost~\cite{chen2016xgboost} machine learning (ML) model to rapidly predict ESP charges, we proposed a charge assignment method that integrates seamlessly into existing open-source pipelines with no additional costs compared to well-established workflows, as the simulation procedure remains unaltered. 

Here, we apply the same approach to BFE calculations, characterized by a more complex and heterogeneous environment inside the protein compared to an aqueous solution.
Previous studies have compared AM1-BCC and restrained ESP (RESP) charges~\cite{bayly1993well, woods2000restrained} on absolute~\cite{huggins2022comparing} and relative~\cite{sun2022assessing} BFE calculations, finding no significant difference in performance. Even ABCG2 charges~\cite{he2020fast, he2025abcg2}--a novel fitting of bond correction terms in AM1-BCC--despite their success in improving accuracy of HFE calculations~\cite{he2025abcg2, behera2025evaluation} did not prove successful in improving BFEs~\cite{behera2025evaluation}. Altogether, these findings discourage from trying to improve the accuracy of BFE calculations solely by refining the electrostatic parametrization. However, previous studies were limited to a small number of systems--eight in Ref.~\cite{sun2022assessing} and three in~\cite{huggins2022comparing}--thus limiting possible interpretations of their results. Ref.~\cite{behera2025evaluation} considered instead 12 systems--here the term ``system'' is used to refer to the protein with its congeneric series, rather than a single protein-ligand couple--but yet renounced to gain insights into how different chemical environments might favor a certain charge assignment over another. 

In this work, we make a step towards an environment-aware charge assignment capable of selecting \textit{a priori} which charging scheme is most likely to better describe each system. 
We start by presenting a polarized version of the model proposed in our previous work~\cite{hilfiker26}. There, we trained an XGBoost model to infer gas-phase ESP charges from atomic descriptors generated by the MACE-OFF23 ML-FF~\cite{kovacs2025mace}. The training structure contained all the compounds in the gas-phase version of the Aquamarine (AQM) dataset derived with density function theory (DFT)~\cite{medrano2024dataset}. The training set covered drug-like molecules on a wide array of sizes (from 2 to 92 atoms), containing H, C, N, O, F, P, S, and Cl elements.
To distinguish between the two models, we will from now on refer to the previous version (named simply ``1-shot'' in the original publication~\cite{hilfiker26}) as X-ESP (XGBoost-ESP) and to the charge assignment presented in this work as XP-ESP (Polarized X-ESP). 
The proposed model adds partial condensed-phase polarization in the geometrical encoding, resulting in protein-ligand electrostatic interactions which are stronger than those obtainable with X-ESP, but weaker than those derived with AM1-BCC. The latter, in fact, includes effectively polarization by adopting as reference the HF/6-31G* level of theory, which is known to over-polarize gas-phase dipole moments on average by 10-15\% compared to experimental values~\cite{jakalian2000fast, hickey2014benchmarking,zhou2020benchmarking}.  
The proposed model improves ranking on four systems over a first selection of eight systems taken from the OpenFF benchmark dataset~\cite{hahn2022best}. 
We then employ the recently proposed QUEDSol framework~\cite{hilfiker2026vacuum} to analyze QM signatures of the involved ligands and unveil a trend in the performance of the calculations. XP-ESP is more successful in systems characterized by weak electrostatic interactions, where AM1-BCC tends to overestimate them. To quantify the boundary between \textit{weak} and \textit{strong} electrostatics, we train a support vector machine (SVM) classifier~\cite{cortes1995support} on all the ligands of these systems. 
We then asses the capacity of the found surface to act as a discriminator boundary by testing it on a novel selection of three systems.
Finally, we test XP-ESP RBFE calculations on three charged systems, further confirming the previous results.

\section{Methods}
\subsection{The XP-ESP Charge Model}
The XP-ESP model is a polarized version of the recently proposed X-ESP~\cite{hilfiker26}. X-ESP leverages the MACE-OFF23~\cite{kovacs2023evaluation} ML-FF to generate atomic embeddings of an input molecule. Charges are then predicted independently for each atom with an XGBoost~\cite{chen2016xgboost} model on the produced embeddings. A charge redistribution step enforces conservation of the total charge. X-ESP was trained on gas-phase geometries from the Aquamarine (AQM) dataset and gas-phase ESP charges computed with the hybrid functional PBE0~\cite{adamo1999toward,ernzerhof1999assessment}.

XP-ESP adopts the same workflows, with the only difference of being trained on solvated geometries. AQM, in fact, reports for the same compounds, geometries optimized both in vacuum and in implicit water. Crucially, the charge calculation was still computed in gas-phase, but on geometries from the condensed-phase. The core hypothesis is that the three-dimensional structure a solute assumes in water partially reflects the perturbation of the electron density induced by solvation. At the same time, calculating the electrostatic potential without an external electric field avoids obtaining full condensed-phase charges. The RBFE calculations, in fact, require evaluation in two different environments: water and the more hydrophobic binding pocket. To ensure closure of the thermodynamic cycle, however, the same charges must be used in the two legs. The resulting XP-ESP charges can be viewed as an intermediate description: they incorporate a geometric imprint of solvation-induced polarization, while avoiding the full polarization associated with an explicit condensed-phase electrostatic environment.

ESP charges have been computed with Gaussian16~\cite{g16} using the Merz-Kollman scheme~\cite{singh1984approach,besler1990atomic}, the PBE0 level of theory~\cite{adamo1999toward,perdew1996rationale} and def2-TZVP~\cite{weigend2005balanced,weigend2006accurate} basis set.

After generating MACE-OFF descriptors and ESP charges for all atoms in the solvated version of AQM, training and test data were obtained with a 90-10 random split. The number of samples resulting from this procedure was 2,656,776 for training and 295,200 for test.
The elements covered by AQM, and therefore by X-ESP and XP-ESP, are C, N, O, F, P, S, and Cl.

The hyperparameters of the XGBoost model were selected with an Optuna search~\cite{akiba2019optuna}. A total of 100 sequential trials were performed, minimizing the mean root mean squared error (RMSE) estimated by five-fold cross-validation on the training data. The search space comprised 100–1,000 estimators, maximum tree depth of 2–10, learning rate of 0.001–0.1 (log-uniform), subsampling and column subsampling fractions of 0.5–1.0, gamma of 0–0.5, and L1 and L2 regularization parameters of 0.01–10 (log-uniform).
The optimized model used 841 trees with a maximum depth of 9 and a learning rate of 0.078. Row and feature subsampling fractions were 0.985 and 0.694, respectively. The minimum split-loss reduction (gamma) was 0.016, and L1 and L2 regularization coefficients were 0.643 and 6.393, respectively.
\subsection{System selection}
Three systems selections were performed, one for each stage of the analysis. When available, we favored structures and experimental data from the OpenFF benchmark dataset~\cite{hahn2022best}, as data are carefully curated by the community in terms of tautomeric and protonation states, as well as stereochemistry. As a consequence, many systems contain less ligands than the original publications. It is the case, for instance, for CMET and CDK2, with 5 and 9 ligands respectively, against the 24 and 16 of the original publications. We resorted instead to the Schr\"odinger dataset~\cite{ross2023maximal} when the analysis required more systems than available in the favored source. 

The first selection was restricted to neutral systems to ensure a fair comparison between AM1-BCC and the ML models, as they were trained uniquely on non-charged compounds. To this end, all systems in the OpenFF dataset respecting this requirement were selected: CMET, CDK2, HIF2$\alpha$, P38, PDE2, PFKFB3, and TYK2. To compensate for the limited size of the ligand series in CMET, we selected an extra system from the Schr\"odinger dataset: frag\_liga. 
All ligands containing Br were discarded, as not available in the training set. This brought to exclude one ligand from CDK2 and two from PFKFB3.

The analysis of the BFEs obtained on the first selection of systems enabled the formulation of a charge-selection rule. The subsequent analysis aimed at validate said rule. As all neutral systems available had already been selected previously, we selected three new systems with as few charged ligands as possible. This way, we could eliminate the charged compounds without reducing notably the series' size. This criterion led to selecting CDK8 from OpenFF dataset--with only one charged ligand--and HNE and JNK1 from Schr\"odinger dataset, with four and two charged ligands, respectively.

Finally, to explore the limitations of XP-ESP when tested on systems out of the training distribution, three charged systems were selected from the OpenFF dataset: MCL1 (all ligands with charge $-1\ e$), SHP2 ($+1 \ e$), and TNKS2 (21 neutral ligands and 6 with charge $+1 \ e$).
\subsection{Electrostatic Interaction Calculations}
\label{sec:elec_int}
To get insights into how the electrostatic component of the potential energy differs within the three charge schemes, we computed protein-ligand electrostatic interactions for the eight considered neutral systems that we initially selected. We then built the distributions in Fig.~\ref{fig:rbfe_elec} to compare the corresponding magnitudes.
 
Protein–ligand electrostatic interactions were evaluated using a single-structure, pairwise Coulomb model. Protein structures were supplied as crystal structures in the OpenFF benchmark dataset~\cite{hahn2022best} (Schr\"odinger dataset~\cite{ross2023maximal} for frag\_liga). Protein atomic partial charges were assigned using the Amber ff14SB force field in OpenMM~\cite{maier2015ff14sb, eastman2023openmm}. Protein coordinates were taken directly from the input PDB structures. 
For each ligand, atomic coordinates were obtained from the corresponding three-dimensional SDF conformer, retaining explicit hydrogen atoms. The electrostatic potential generated by the protein was evaluated independently at the position of each ligand atom $i$ as
$$\phi_i = k_c \sum_{j \in \text{protein}} \frac{q_j^{prot}}{r_{ij}}$$
where $q_j^{prot}$ is the partial charge of protein atom $j$ in elementary charge units, $r_{ij}$ the distance between ligand atom $i$ and protein atom $j$ in \si{\angstrom}, and $k_c$ is a factor to express energies in kcal/mol, equivalent to $332.0637\ kcal \ \si{\angstrom} \ mol^{-1} \ e^{-2}$.\\
The protein-ligand interaction energy was subsequently calculated by contracting this potential with the ligand atomic charges
$$E_{elec} = \sum_{i \in \text{ligand}} q_i^{lig} \phi_i$$
For every ligand, this calculation was repeated using three alternative ligand charge assignments: X-ESP, XP-ESP, and semiempirical AM1-BCC charges. The same protein coordinates and ff14SB-derived protein charges were used for all three calculations, such that differences in the resulting interaction energies reflect only the ligand charge model. No distance cutoff was applied; hence, all protein atoms contributed to each ligand atom’s electrostatic potential.
\subsection{Relative Binding Free Energy Calculations}
Relative binding free energy (RBFE) calculations were performed for ligand transformations across 14 protein–ligand systems using OpenFE version 1.3.1~\cite{alibay2025openfe, eastman2010ccma, eastman2010efficient, eastman2010openmm, chodera2011replica}. Three ligand charge models, X-ESP, XP-ESP, and AM1-BCC, were evaluated for the CDK2, cMET, frag\_liga, HIF2$\alpha$, P38, PDE2, PFKFB3, and TYK2 systems. For CDK8, HNE, JNK1, MCL1, SHP2, and TNKS2, calculations were performed using XP-ESP and AM1-BCC charges only. The latter were generated through the AmberTools Toolkit Wrapper of OpenFF~\cite{mobley2018escaping,jeff_wagner_2024_13375686}. For a given system and charge model, the ligand partial charges were assigned before construction of the alchemical transformations, and all subsequent RBFE calculations used the resulting fixed ligand charge assignment. Importantly, to enable a direct comparison of BFE prediction-performance with different charge assignments, the same transformation networks were used.

Ligand transformation networks were generated using the LoMap~\cite{liu2013lead} network-generation functionality implemented in OpenFE, in its minimal spanning fashion. This way, we reduced to amount of transformations to compute, while, at the same time avoiding loops that would make less direct the comparison of reconstructed BFEs. Each edge in a network represented an alchemical transformation between a pair of ligands and was simulated in both the protein-bound complex and aqueous solution.
Alchemical transformations were prepared and simulated using the OpenFE method with the name \texttt{RelativeHybridTopologyProtocol}. Each transformation employed 15 alchemical $\lambda$-windows and was repeated independently three times. Replica-exchange molecular dynamics was used to enhance sampling across the alchemical states. Each repeat included energy minimization for 5,000 steps, followed by 1 ns of equilibration and 5 ns of production simulation per alchemical replica. Free energy differences were estimated using the multistate Bennett acceptance ratio (MBAR) estimator~\cite{shirts2008statistically}.

Simulations were conducted in the isothermal–isobaric ensemble at 298.15 K and 1 bar. Systems were solvated using explicit TIP3P water~\cite{jorgensen1983comparison} in cubic periodic boxes with a minimum solute-to-box-edge padding of 1.2 nm. Long-range electrostatic interactions were treated using particle-mesh Ewald (PME) summation~\cite{darden1993particle}, with a real-space nonbonded cutoff of 1.0 nm. Hydrogen-containing bonds were constrained, water molecules were treated as rigid, and hydrogen masses were repartitioned to 3 amu, enabling use of a 4 fs integration timestep. Langevin dynamics with a collision rate of 1 ps$^{-1}$ was used for temperature control, and pressure was regulated using a Monte Carlo barostat. Protein parameters were assigned using the Amber ff14SB force field~\cite{maier2015ff14sb}, while GAFF-2.11 was used to parametrize the ligands~\cite{wang2004development}.

The resulting pairwise relative free energies were combined and analyzed with the \texttt{Cinnabar} library of the OpenFE suite to reconstruct absolute binding free energies with a maximum likelihood estimator (MLE). The resulting BFEs are defined up to an arbitrary additive constant. To enable a direct comparison with measured BFEs an offset was applied individually for each ligand series, by adding the averaged difference of measured and predicted BFE, Ranking-metrics of BFE are not affected by this offset.

In total, aggregating the 14 systems and the different charge assignments, we evaluated 695 edges. As each edge consisted of a transformation in the complex and one in water, we computed a total of 1,390 transformations. Each transformation consisted of three independent simulations of 15 $\lambda$-windows, with each window simulated for 5 \si{\nano\second}. The aggregated simulated time was hence 156 \si{\micro\second} in each environment.

\subsection{QUEDSol Analysis of Protein-Ligand Systems}
We recently proposed the QUEDSol framework to rapidly generate ensemble-averaged quantum mechanical descriptor of molecules in solution~\cite{hilfiker2026vacuum}. We used QUEDSol to obtain many body dispersion energies $E_{MBD}$~\cite{tkatchenko2012accurate, ambrosetti2014long} and polarizabilities $\alpha$ of all investigated ligands, to which we added the fraction of charged residues in the binding pocket.
The binding pocket was defined independently for each ligand as the set of unique protein residues containing at least one atom, including hydrogen, within 5.0 \si{\angstrom} of any ligand atom. Protein–ligand distances were derived from the coordinates of the protein structure and the corresponding ligand conformer. All residues from this selection found to be charged were counted separately.
Each residue was counted once, irrespective of the number of atoms or contacts it contributed. The charged-residue fraction was calculated for each ligand-specific pocket as
$$f_{charged} = \frac{N_{charged}}{N_{pockets}}$$
To find the coordinates of the plane separating systems where XP-ESP is beneficial from those where AM1-BCC is, a linear support-vector machine (SVM)~\cite{cortes1995support} was trained on the first selection of systems, excluding CMET. 
The systems were divided into two classes. Those where XP-ESP improved ligand ranking (HIF2$\alpha$, PDE2, and P38, 85 ligands in total) were assigned class 0, those where AM1-BCC obtained the best ranking (CDK2, frag\_liga, PFKFB3, and TYK2, 63 ligands) were assigned to class 1.

The classifier used the three features described above: dispersion energy $E_{MBD}$, isotropic polarizability $\alpha$, and the fraction of charged residues in the binding pocket $f_{charged}$. Prior to model fitting, all features were standardized to zero mean and unit variance using sklearn's \texttt{StandardScaler}~\cite{pedregosa2011scikit}. A linear SVM with regularization parameter $C=1.0$ was then fitted to the standardized data. The resulting decision boundary is a plane defined by the equation
$$11.8023 E_{MBD} + 0.0510 \alpha + 17.0048 f_{charged} -6.7624 = 0$$
Classification performance was evaluated both on the complete dataset used for fitting and by five-fold stratified cross-validation. The latter was performed through the complete preprocessing-and-classification pipeline, such that standardization was fitted separately within each cross-validation training fold. 

\section{Results and Discussion}
\subsection{XP-ESP Prediction Accuracy}
Prior to testing XP-ESP on RBFE calculations, we validated its accuracy as a charge predictor. 
The model performance on the test set are good, with a root mean squared error (RMSE) of 0.05 \si{e}.
Exactly as it was shown for X-ESP in its original publication~\cite{hilfiker26}, the error does not distribute evenly across atom types.
Table~\ref{tab:rbfe:rmse} reports the RMSE for the most common atom types in the set as identified with OpenBabel~\cite{o2011open}. The table also compare XP-ESP accuracy to X-ESP, revealing no significant differences. The atom types that get predicted the best are Hydrogen, sp$^2$-hybridized Oxygen, and Chlorine. The most challenging types are instead the sp$^3$ hybridization of Carbon and Nitrogen, as well as Amine Nitrogen.

\begin{figure}[t!]
 \centering
 \includegraphics[width=1.0\linewidth]{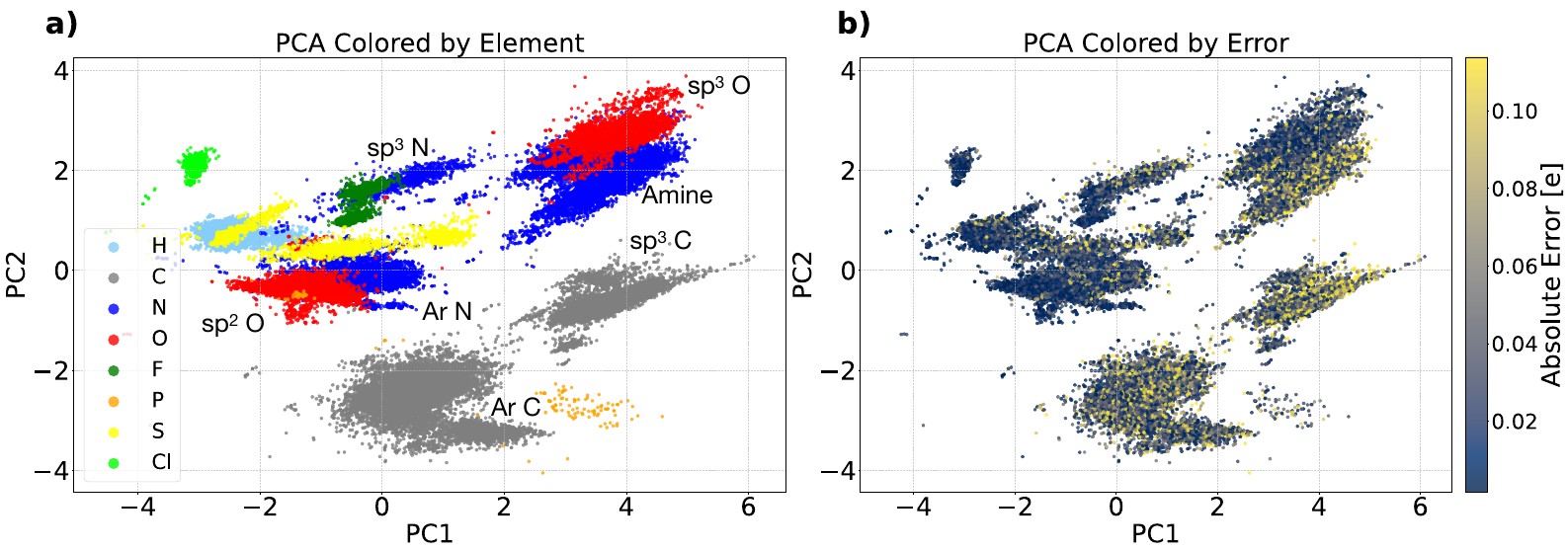}
 \caption{a) 2D PCA projection of atomic descriptors colored by element. Elements cluster together, with different atom types of the same element grouping in separate cluster. The adopted descriptors are therefore capable of capturing different chemical environments within the same elements.
 b) Same projection but colored by prediction error.
 }
 \label{fig:pca}
 \end{figure}

The different atom types are located in different regions of the descriptor space. Fig.~\ref{fig:pca} shows a 2-component principal component analysis (PCA)~\cite{pedregosa2011scikit} of the atomic embeddings in the test set colored by element (a) and prediction error (b). The figure shows how atomic types group together, while different types of the same element group in different clusters. In our previous publication~\cite{hilfiker26} we concluded that the descriptors underlying X-ESP, \textit{i.e.}, the MACE-OFF descriptors were capable of capturing differences in the local atomic environment for different atom types of the same element. The current analysis confirms that finding also on XP-ESP, meaning that said capacity transfers to condensed-phase geometries. 

\begin{table}[t!]
    \centering
    \caption{RMSE for Most Common Atom Types in Test Set}
    \resizebox{\linewidth}{!}{%
    \begin{tabular}{lcccccccccccc} % l = left align, c = center align
        \toprule
        % Header row
        & H & Ar C & $\text{sp}^3$ C & Amine & $\text{sp}^3$ N & Ar N & $\text{sp}^3$ O & $\text{sp}^2$ O & F & P & S & Cl \\
        \midrule
        % Rows
        X-ESP & 0.02 & 0.06 & 0.09 & 0.08 & 0.07 & 0.05 & 0.03 & 0.02 & 0.01 & 0.05 & 0.05 & 0.01\\
        XP-ESP & 0.03 & 0.06 & 0.09 & 0.08 & 0.07 & 0.05 & 0.04 & 0.02 & 0.02 & 0.06 & 0.06 & 0.02\\
        \bottomrule
    \end{tabular}
    }
    \label{tab:rbfe:rmse}
\end{table}

\begin{figure}[t!]
 \centering
 \includegraphics[width=0.6\linewidth]{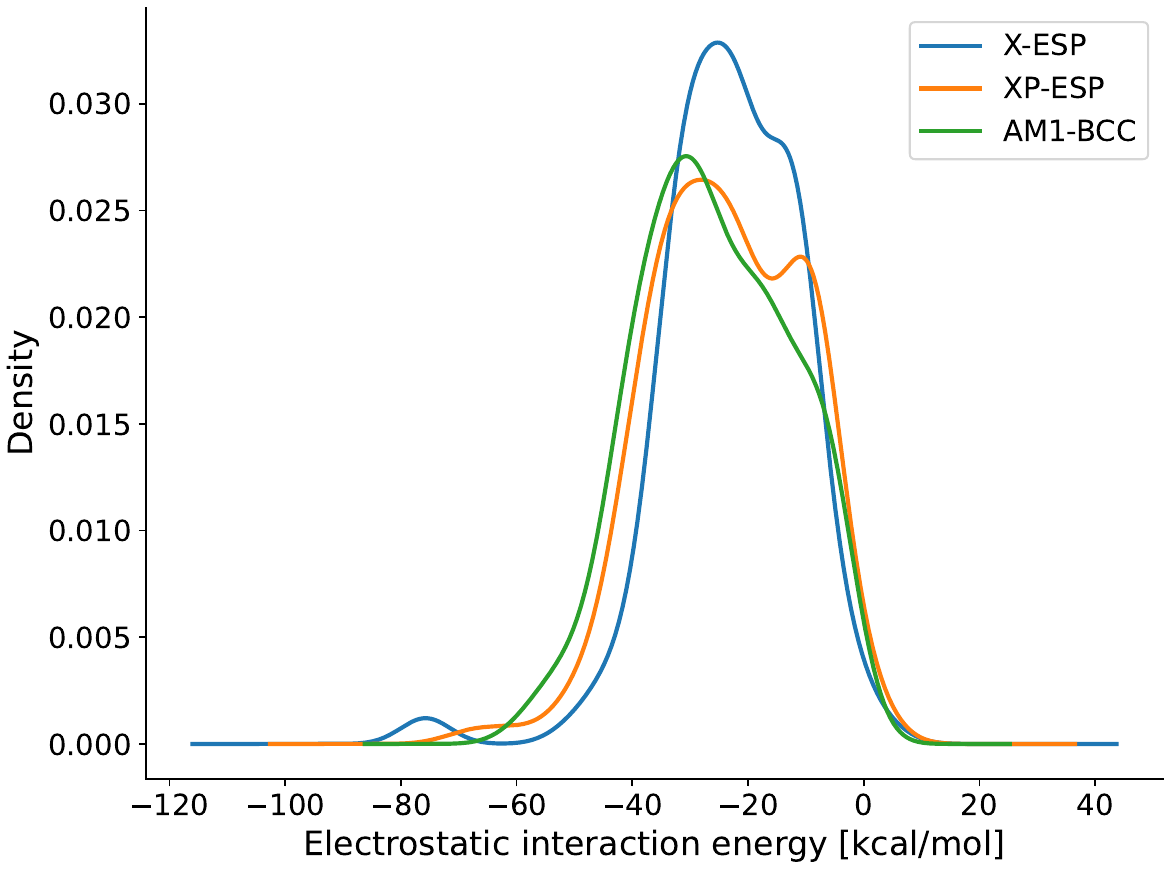}
 \caption{Kernel density estimate (KDE) of electrostatic interaction energy across eight proteins and the corresponding ligand congeneric series, for a total of 153 ligand-protein pairs. X-ESP produces the weakest interactions, whereas AM1-BCC the strongest. XP-ESP produces a polarization in between, which results beneficial for systems with weak electrostatic interactions, such as HIF2$\alpha$ and P38.
 }
 \label{fig:rbfe_elec}
 \end{figure}

Having shown that X-ESP and XP-ESP do not show any significant difference in quality of the predictions, we proceed by analyzing the interactions each charging scheme generates. The diverse polarization within AM1-BCC, X-ESP, and XP-ESP, in fact, implies different magnitudes of ligand-protein interactions. Fig.~\ref{fig:rbfe_elec} shows the kernel density estimate (KDE) of the electrostatic interaction energy across 153 protein-ligand pairs, for the three charge assignments considered here. The interaction energy was computed on the coordinates of the corresponding input structure, it is hence not to be interpreted as an averaged quantity.
It is nevertheless valuable for comparing the three charging schemes before running calculations. 
X-ESP produces the weakest interactions, whereas AM1-BCC the strongest. XP-ESP interactions are generally stronger than those derived with X-ESP but weaker than AM1-BCC's, indicating an intermediate charge polarization between those associated with the other two schemes. As it will be discussed later, the strongest interactions obtained with AM1-BCC charges can directly detriment BFE estimates for systems where electrostatic interactions do not play a pivotal role. Such systems, \textit{e.g.} HIF2$\alpha$ and P38, benefit of the weaker polarization induced by XP-ESP, as will be shown later.

In terms of computational cost of the charge assignment, it was already shown in the previous publication~\cite{hilfiker26} that X-ESP assigns charges even faster than AM1-BCC. The preservation of the original architecture makes this finding valid also for XP-ESP. 
\subsection{Binding Free Energies of Neutral Systems}
\begin{figure}[t!]
 \centering
 \includegraphics[width=0.6\linewidth]{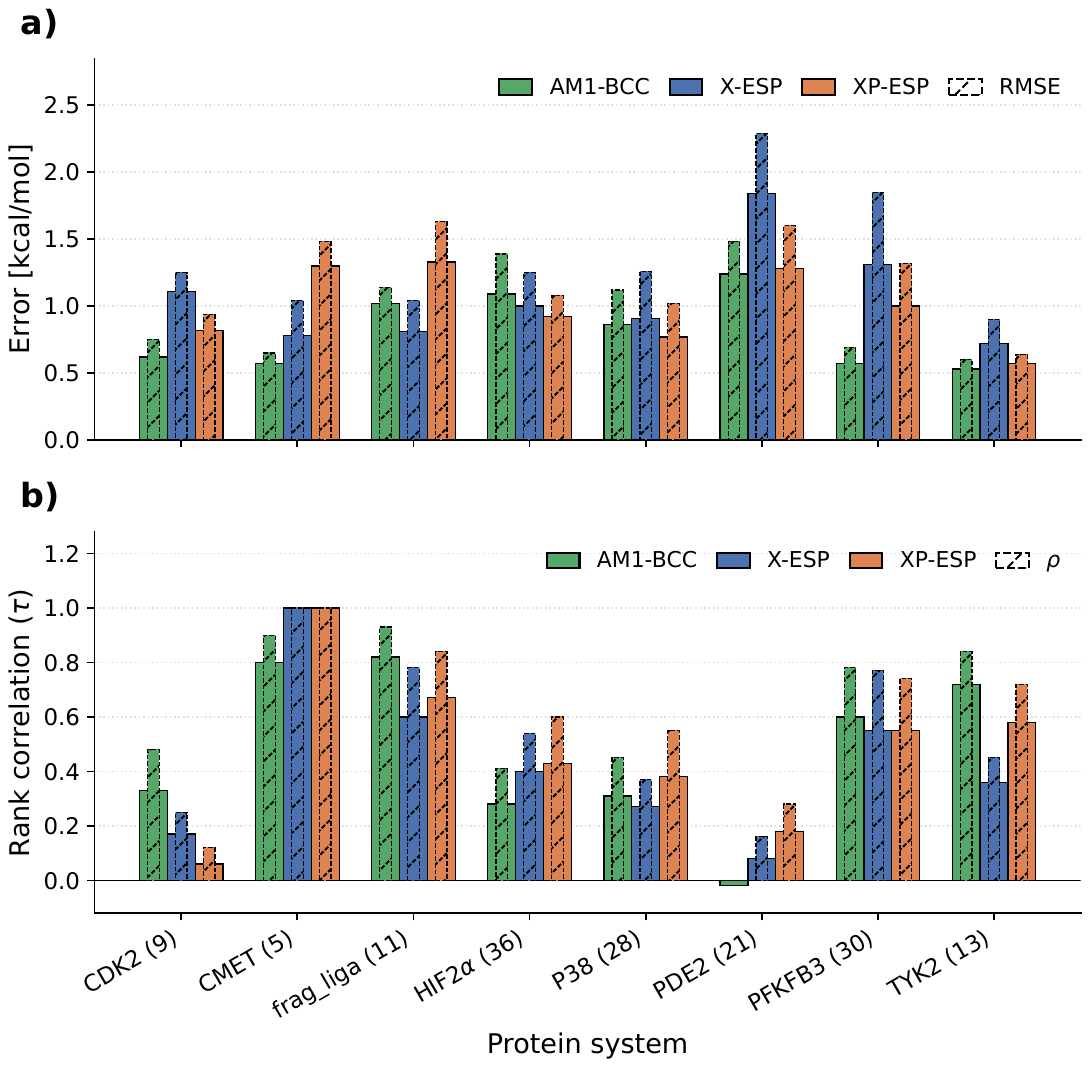}
 \caption{a) Mean absolute error (MAE) and root mean squared error (RMSE, hatched) of predicted BFE compared to measured values for the eight neutral systems considered in this study. The number of ligands in each series is given in parenthesis after the protein name. X-ESP produces the largest errors. AM1-BCC and XP-ESP performance are comparable on PDE2 and TYK2, while the proposed method works better on HIF2$\alpha$ and P38.
 b) Kendall's $\tau$ and Spearman $\rho$ (hatched bars) of predicted BFE compared with measured values. Performance are highly system dependent, with XP-ESP delivering better ranking on systems where AM1-BCC performs particularly poorly, \ie half of them. The only system with poor performance is CDK2, although the reduced size of the series (9 ligands) limits the robustness of the results. On frag\_liga, PFKFB3, and TYK2, it shows elevated ranking capabilities, although inferior than AM1-BCC.
 }
 \label{fig:rbfe_metrics}
 \end{figure}

Fig.~\ref{fig:rbfe_metrics}(a) shows the mean absolute error (MAE) and root mean squared error (RMSE) on the BFE reconstructed with the three sets of charges, for each system. The same values are reported, alongside with the FEP+ values in Tab.S1 in the supplementary information (SI). The largest errors are generally obtained by X-ESP. XP-ESP errors are larger than AM1-BCC's on four systems and comparable on two. HIF2$\alpha$ and P38 are the only systems where it reduces the error. Interestingly, these systems were flagged by a recent study benchmarking OpenFE against FEP+ as challenging for OpenFE~\cite{baumann2026large} and XP-ESP manages to reduce their gap to previously reported FEP+ results (Tab.S1).\\ 
In drug discovery applications, achieving reliable BFE-ranking is more important than obtaining small BFE errors. For this reason Fig.~\ref{fig:rbfe_metrics}(b) reports Kendall $\tau$ and Spearman $\rho$ for the same systems. The figure includes CMET for completeness, although a correlation measure on five samples is not significant.  
XP-ESP improves notably the ranking on HIF2$\alpha$, P38, and PDE2. The systems where it does not improve, excluding CDK2 which also has few ligands, are all systems where the ranking is already high, hence there is limited room for improvement. In this case, however, XP-ESP still assures high ranking, with the largest gap being in TYK2, where $\rho$ drops by 0.12, from 0.84 to 0.72.\\
From this discussion, it appears that there is no evident benefit in using X-ESP charges in RBFE calculations, despite their close approximation of high-level QM charge distributions and the advantages they showed in HFE calculations. This confirms the findings of previous works, as described in the introduction part~\cite{sun2022assessing, huggins2022comparing, behera2025evaluation}, on an heterogeneous selection of systems. Moreover, X-ESP seems not only not beneficial, but detrimental for the majority of systems. This might be due to the adopted PBE0~\cite{adamo1999toward, perdew1996rationale} hybrid functional, which lacks the \textit{fictitious} polarization added by HF/6-31G*. The different polarization state introduced in XP-ESP, on the other hand, can notably improve ranking of systems where semiempirical charges provide poor predictions. In the next section, the systems are analyzed through the QUEDSol descriptors~\cite{hilfiker26} to understand QM-level differences between these systems and those where AM1-BCC produces high rankings.

\subsection{QUEDSol Analysis of the Binding Pockets}
The previous section proposed XP-ESP as an alternative charge assignment method, but its capacity to improve BFE estimates was highly system-dependent. Understanding the systems where its employment is beneficial could result in a discrimination rule to automatically assign the appropriate charges. To this end, the systems can be divided into two classes. Hereafter, we refer to the systems for which XP-ESP improved BFE ranking--HIF2$\alpha$, P38, and PDE2 (85 ligands in total)--as class 0. We refer to the systems for which AM1-BCC produced the best ranking--CDK2, frag\_liga, PFKFB3, and TYK2 (63 ligands in total)--as class 1. We exclude CMET from the following analysis because of its limited number of ligands.

Classification at the series level, where all ligand transformations within a series use the same charge model, limits the number of independent samples. Classification at the individual-ligand level is not meaningful because BFEs are reconstructed by MLE over the entire transformation network. An alternative is classification at the transformation level, i.e., identifying which charge model yields the more accurate $\Delta \Delta G$ for each transformation. We found that, if the better-performing charge model could be identified \textit{a priori}, the reconstructed  $\Delta G$ values would improve for most systems (Table S1). However, differences between AM1-BCC and XP-ESP are often comparable to the simulation uncertainties, making such assignments prone to substantial label noise. Adopting AM1-BCC as a default and identifying only transformations for which XP-ESP is expected to improve accuracy could reduce this ambiguity, but would substantially reduce the training data available for classification. We therefore retain the series-level classification as the most consistent basis for the following analyses, while acknowledging the statistical limitations arising from the small number of independent systems.

As a first analysis, we examined the chemical composition of ligands in the two classes, as described in \textbf{Section 2} in the SI. Ether was the only functional group significantly enriched in either class, occurring in all class 0 ligands but only 17 class 1 ligands. Because chemical composition alone does not capture differences in ligand electronic properties or binding-pocket environments, we used the recently proposed QUEDSol framework~\cite{hilfiker26} to generate electronic descriptors for the ligands in each system. We could not find any significant difference between the two classes in the QUEDSol-space (\textbf{Section S3}), suggesting that the analysis should not focus only on the ligands, but rather include also pocket descriptors. Therefore, we supplemented these descriptors with the fraction of charged residues in the binding pocket, defined as residues within 5\si{\angstrom} of any ligand atom.

The analysis of the QUEDSol + pocket descriptors reveals that these two classes can be linearly separated by a plane in the three--dimensional space spanned by dispersion energy $E_{MBD}$, molecular polarizability $\alpha$, and fraction of charged residues $f_{charged}$. The separation can be visually seen in the ($E_{MBD}$, $\alpha$, $f_{charged}$) space (Fig.S5), whereas for quantifying the boundary between the two regions, an SVM classifier was trained, as explained in the Methods section.
\begin{figure}[t!]
 \centering
 \includegraphics[width=0.9\linewidth]{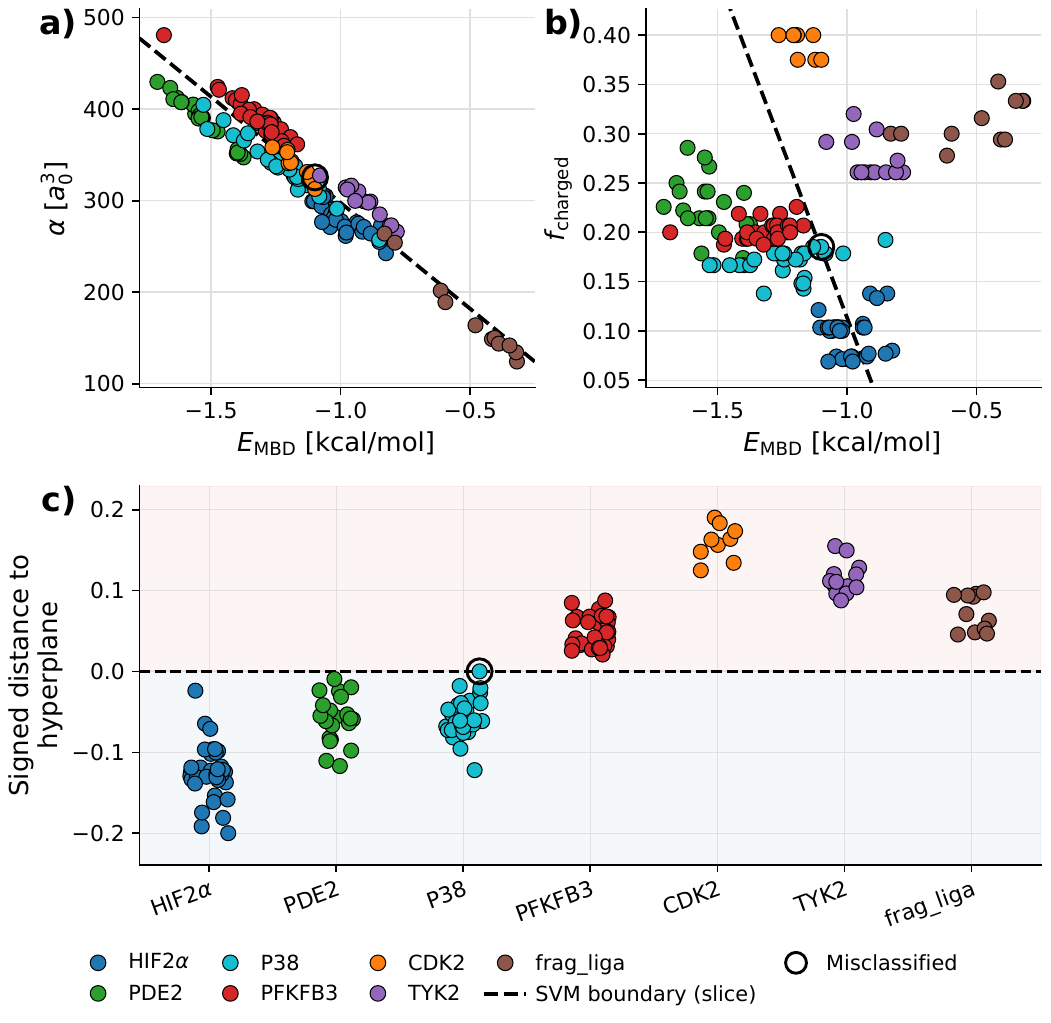}
 \caption{Linear separation of the two ligand classes in ($E_{MBD}$, $\alpha$, $f_{charged}$). Points are colored by protein (class 0: HIF2$\alpha$, PDE2, P38 -- 85 ligands; class 1: PFKFB3, CDK2, TYK2, frag\_liga -- 63 ligands). A linear SVM yields 0.993 training and 0.959 5-fold CV accuracy, with one misclassified ligand (circled), belonging to P38. Panels (a) and (b) show 2D projections with the decision boundary evaluated at the mean of the omitted feature; the dashed lines therefore do not fully separate the points, highlighting that all three features contribute. Panel (c) shows the signed distance of each ligand to the full 3-D hyperplane in the original feature space; the dashed line at zero marks the boundary.
 }
 \label{fig:plane}
 \end{figure}

Figs.~\ref{fig:plane}(a) and (b) show a 2-D projection of the points on the ($E_{MBD}$, $\alpha$) and ($E_{mbd}$, $f_{charges}$) spaces, respectively. These projections suggest that employing XP-ESP is likely to improve predictions on series with strong van der Waals interactions and small polarizability, interacting with a weakly charged pocket. In some of these cases, the strong electrostatic interactions produced by AM1-BCC charges and depicted in Fig.~\ref{fig:rbfe_elec} might overestimate interactions that are, in truth, weaker. This seems to be the case for P38, where the average electrostatic interaction between the protein and its ligands is $-41.42 \ \text{kcal/mol}$ with AM1-BCC charges and $-36.01 \ \text{kcal/mol}$ with the better-performing XP-ESP. The same happens for HIF2$\alpha$, another class 0 system, although the magnitude difference is smaller: $-16.60 \ \text{kcal/mol}$ with AM1-BCC against $-14.06 \ \text{kcal/mol}$ with XP-ESP. These numbers cannot be considered conclusive, as relative to a calculation on one structure rather than a dynamic profile. Nevertheless, they suggest a possible trend of overestimation of electrostatic contributions when AM1-BCC charges are employed on systems where other interactions \textit{e.g.} dispersion ones, play an important role. On the other hand, in systems where highly polarizable ligands bind to a charged pocket, the stronger polarization they produce seems to be beneficial.

Fig.~\ref{fig:plane}(c), reports the distance from the fitted plane for each ligand in each system. The systems with the largest performance differences--HIF2$\alpha$, CDK2, TYK2, frag\_liga--are reasonably far from the discrimination border, but systems with a less pronounced gap--PDE2, P38, PFKFB3--show one or more ligands close to it.

\begin{figure}[t!]
 \centering
 \includegraphics[width=0.8\linewidth]{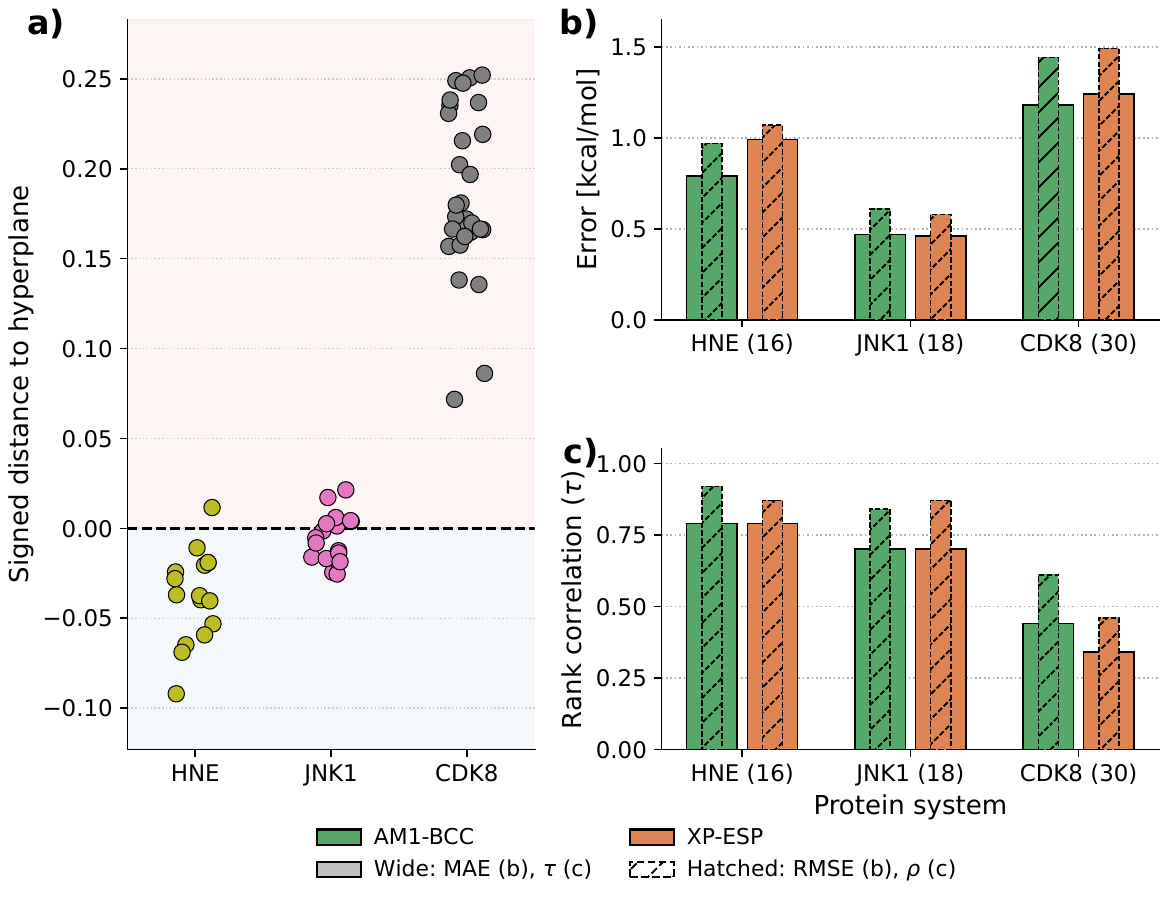}
 \caption{a)Projection of HNE (olive), JNK1 (pink), and CDK8 (gray) on the ($E_{MBD}$, $\alpha$, $f_{charges}$) space. Their features' values are compared with the plane drawn in Fig.~\ref{fig:plane} to estimate their class belonging. HNE contains ligands belonging mostly to the negative distance region, JNK1 lies across the boundary with 11 ligands below and 7 above, while CDK8--30 ligands--lies largely above it.
 b) MAE and RMSE (striped bars) of the reconstructed predicted BFEs compared to the measured value for the three systems. 
 c) Kendall $\tau$ and Spearman $\rho$ (striped bars) correlations of the reconstructed predicted BFEs in comparison with measured values for the three systems.
 }
 \label{fig:plane_valid}
 \end{figure}

To test whether the obtained surface can be used for discriminating the usage of XP-ESP over AM1-BCC, three more systems were selected: HNE, JNK1, and CDK8. As shown in Fig.~\ref{fig:plane_valid}, they occupy complementary regions of the descriptor space. HNE lies mostly below the plane, while CDK8 above it. JNK1 represents an intermediate case, with 11 ligands below the plane, and 7 above.

Fig.~\ref{fig:plane_valid} also shows the performance metrics on these three systems in terms of errors (Fig.~\ref{fig:plane_valid}(b)) and ranking (Fig.~\ref{fig:plane_valid}(c)) of predicted BFEs compared to measured values. XP-ESP and AM1-BCC perform almost indistinguishably on HNE and JNK1, where both achieve high ranking performance. The system above the plane--CDK8--is instead described much better with AM1-BCC charges. These results strengthen the idea of two different regimes determined by key properties of the ligand-protein couples. XP-ESP charges lead to better, or comparable, BFE estimates for systems not strongly electrostatic-driven, whereas they underestimate electrostatic interactions in system where such interactions play a pivotal role. For such system, easily traceable by their distance from the found hyperplane, AM1-BCC charges likely provide a more appropriate description. 

\begin{figure}[t!]
 \centering
 \includegraphics[width=0.6\linewidth]{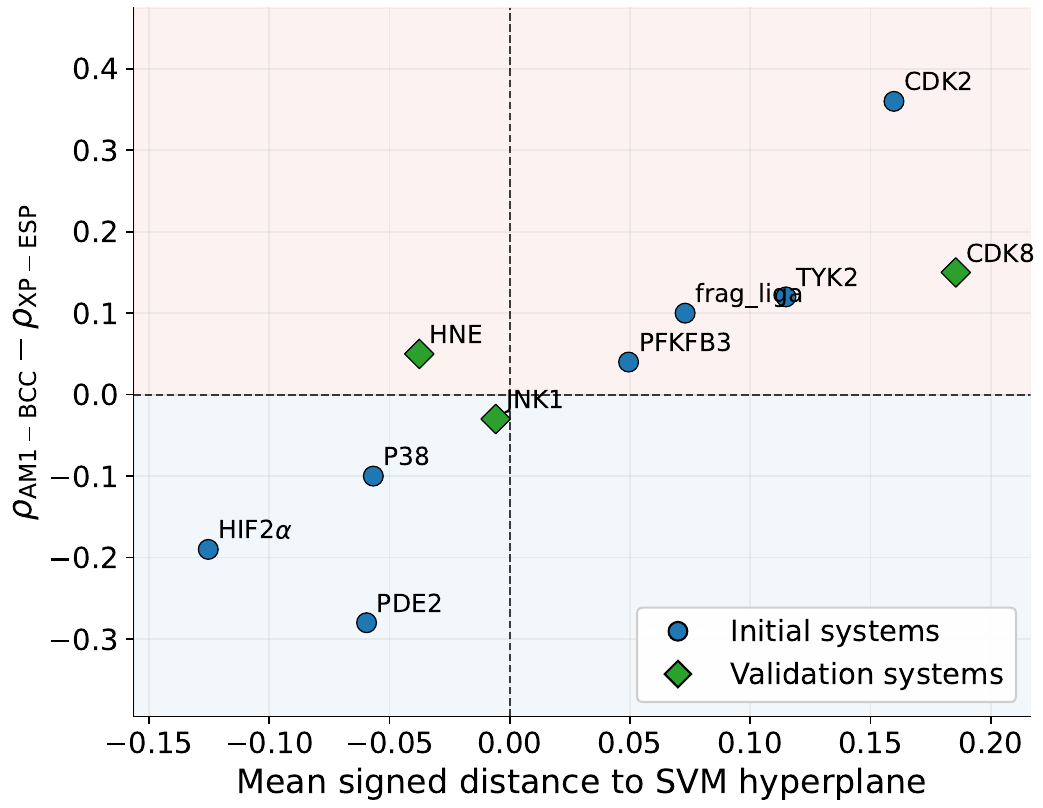}
 \caption{Correlation plot between the difference in Spearman $\rho$ between BFEs evaluated with AM1-BCC and XP-ESP and the mean distance from the hyperplane separating series where use of XP-ESP is beneficial or disadvantageous. The blue bullets identify the systems used for the initial determination of the plane, whereas the green diamonds indicate the three systems used for validation. The plot show a good correlation between these two quantities (Pearson correlation r = 0.86, p-value = 0.001), suggesting an heuristic to discriminate systems where XP-ESP charges are likely improving BFE estimates from those where AM1-BCC charges are more suitable. 
 }
 \label{fig:rbfe:rhodistcorr}
 \end{figure}

These findings enable to formulate a discrimination heuristic to assign to each ligand series charges that are more likely to improve their BFE estimates. The good performance on both models on JNK1 suggest that the boundary between the two regions is not sharp. Also the fact that AM1-BCC performs well on HNE despite it being below the plane does not appear as a contradiction. It fits into the previous finding that the gap between the two methods reduces with the distance from the plane, further suggesting a smooth separation between the two regimes. This trend is pictured in Fig.~\ref{fig:rbfe:rhodistcorr}, where the gap between $\rho$ obtained with AM1-BCC and XP-ESP is compared to the mean distance of the series from the plane, revealing a good correlation between the two quantities (Pearson correlation r = 0.86, p-value = 0.001). Considering new systems will help fine-tuning the discrimination plane and better validate the rule. 

\subsection{Binding Free Energies of Charged Systems}
As a final test-case, we run RBFE calculations on charged systems with AM1-BCC and XP-ESP charges. This is a particularly challenging scenario for XP-ESP, as no charged molecules were included in its training set. Therefore, the model has to reconstruct the total charge from local information only, as a summation over the net charges of individual groups.  
For this final analysis, three systems were selected from the OpenFF dataset: MCL1, SHP2, and TNKS2. 
\begin{figure}[t!]
 \centering
 \includegraphics[width=0.6\linewidth]{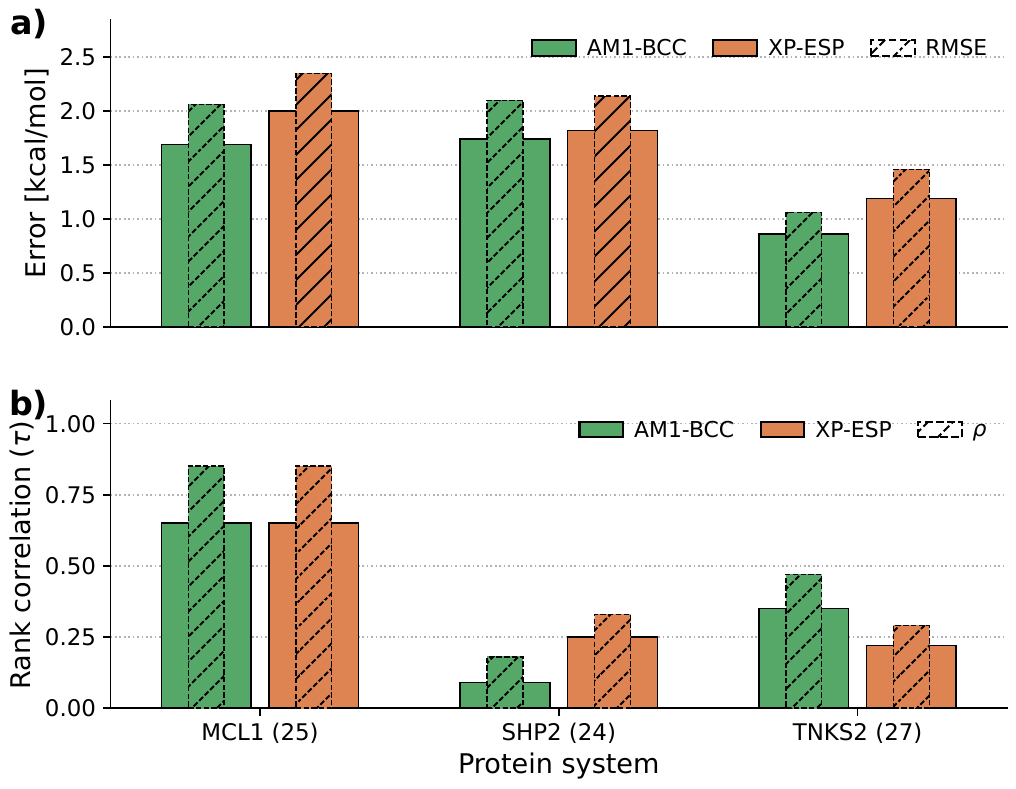}
 \caption{a) Mean absolute error (MAE) and root mean squared error (RMSE, striped bars) of predicted BFEs compared to measured values for the three charged systems considered in this study. XP-ESP errors are generally larger than AM1-BCC's.
 b) Kendall's $\tau$ and Spearman $\rho$ (striped bars) of predicted BFEs compared to measured values for the same systems. Despite the larger errors, XP-ESP obtains the same ranking on MCL1 and a better one on SHP2. The system were XP-ESP performs the worst is TNKS2, with its larger errors being on the neutral subset of ligands rather than on the charged ones.
 }
 \label{fig:rbfe:charged}
 \end{figure}
Fig.~\ref{fig:rbfe:charged} reports the prediction errors and rankings obtained with AM1-BCC and XP-ESP charges. MAE and RMSE were lower when using semi-empirical charges, although not dramatically. As already seen for the neutral molecules, XP-ESP charges can notably improve ranking in systems where AM1-BCC fails (SHP2), while keeping strong performance when AM1-BCC also does (MCL1). TNKS2 is the only system in this selection for which ML-predicted charges deteriorate the ranking, with Spearman $\rho$ dropping from 0.47 to 0.29. Interestingly, both methods perform slightly better on the transformations involving charged ligands than on those involving neutral ones. The MAEs on the RBFE between charged ligands are $0.80 \ \text{kcal/mol}$ (XP-ESP) and $0.63 \ \text{kcal/mol}$ (AM1-BCC) against $1.03 \ \text{kcal/mol}$ and $0.81 \ \text{kcal/mol}$ for the transformations involving neutral ligands. The transformation connecting these two subsets is estimated by XP-ESP with an error of $0.13 \ \text{kcal/mol}$ and by AM1-BCC with an error of $0.74 \ \text{kcal/mol}$. It appears from this discussion that the neutral ligands, rather than the charged ones, pose a challenge to XP-ESP. By performing the QUEDSol analysis described in the previous section on this subset of the series, we observed that 15 out of the 21 neutral ligands lie in the region of the ($E_{MBD}$, $\alpha$, $f_{charged}$) space where XP-ESP is expected to show worse performance than AM1-BCC (Fig.S4 in the SI). This finding acts as a further confirmation of the discrimination rule proposed in the previous section.

From the previous discussion, it appears that XP-ESP, which was trained uniquely on neutral compounds, can be competitive with AM1-BCC also on charged ones. Nevertheless, this could be attributed to the high errors obtained with semi empirical charges--two over three systems exhibit an RMSE larger than $2.0 \ \text{kcal/mol}$--rather than to XP-ESP charges being more realistic. The unconstrained prediction performed by XP-ESP, in fact, manages to account only for a fraction of the total charge: $-0.38e$, on average, for the 25 ligands in MCL1 and $+0.68e$ for the 24 in SHP2. The average atomic corrections induced by the charge redistribution step are, however, small: $0.015e$ for MCL1's ligands, and $0.007e$ for SHP2's. The comparison of XP-ESP charges with those computed with DFT reveals an agreement comparable with that obtained for neutral systems (Tab.S4). This suggests a reliable prediction of local charge distributions within moieties of the ions as it has been observed in the case for neutral molecules, where the missing charge after adding all atomic charges can be described as evenly distributed across the entire molecule.

Altogether, these results indicate that the geometrical structure of neutral molecules, which the atomic descriptors employed in XP-ESP embed, alone encodes information on the local charge distribution with a certain level of transferability to charged systems.
\subsection{Sensitivity of Relative Binding Free Energies to Ligand Charge Assignment}
The previous sections discussed the capacity of the different charge models to reconstruct experimental binding free energies, with a focus on the environmental dependence of the downstream prediction. Here, we discuss how much calculated RBFEs change when the ligand charge model changes. 

\begin{figure}[t!]
 \centering
 \includegraphics[width=1.0\linewidth]{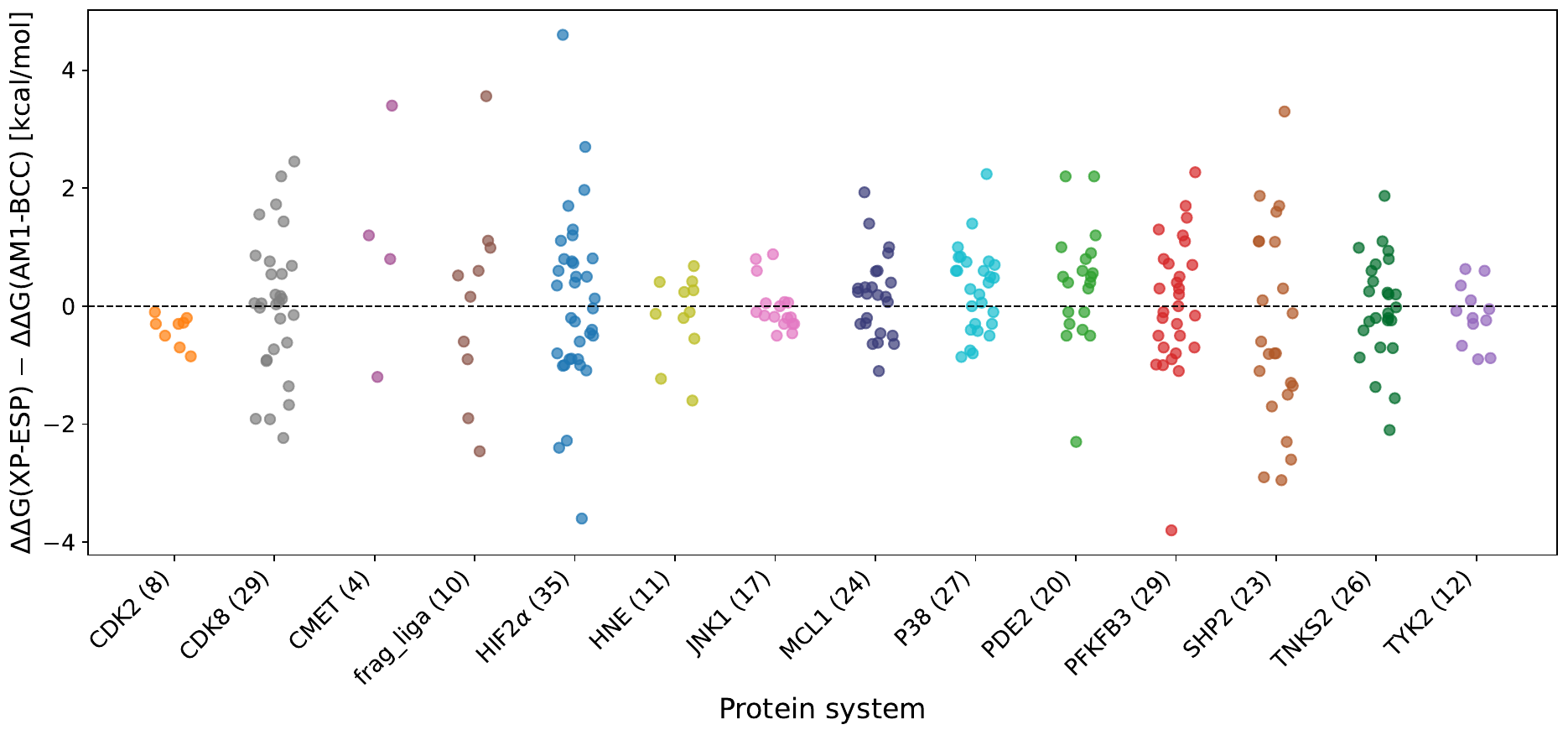}
 \caption{Difference in predicted $\Delta \Delta G$ between XP-ESP and AM1-BCC charges for matched ligand transformations across 14 ligand series, indicated by their protein name. Numbers in parentheses indicate the number of transformations in each series. Positive values indicate higher $\Delta \Delta G$ with XP-ESP; the dashed line marks no difference. Differences are approximately symmetric around zero for most systems, whereas XP-ESP tends to predict higher values for HIF2$\alpha$, MCL1, P38, and PDE2.
 }
 \label{fig:rbfe:difference}
 \end{figure}
 \begin{table}[!tbp]
\centering
\begingroup
\small
\renewcommand{\arraystretch}{0.92}
\begin{threeparttable}
\caption{Effect of Charge Method on Relative Binding Free Energy}
\label{tab:rbfe:difference}
\begin{tabular*}{0.9\linewidth}{@{\extracolsep{\fill}}lrrrr@{}}
\toprule
Protein system\tnote{a} & $N$\tnote{b} & Median\tnote{c}
    & $P_{90}$\tnote{d} & $N_{>1}$\tnote{e} \\
\midrule
CDK2                &   8 & 0.30 & 0.74 &  0 \\
CDK8                &  29 & 0.73 & 1.97 & 10 \\
CMET                &   4 & 1.20 & 2.74 &  3 \\
\texttt{frag\_liga} &  10 & 0.94 & 2.57 &  4 \\
HIF2$\alpha$        &  35 & 0.81 & 2.35 & 12 \\
HNE                 &  11 & 0.41 & 1.23 &  2 \\
JNK1                &  17 & 0.20 & 0.68 &  0 \\
MCL1                &  24 & 0.43 & 1.07 &  3 \\
P38                 &  27 & 0.60 & 0.92 &  2 \\
PDE2                &  20 & 0.50 & 2.20 &  4 \\
PFKFB3              &  29 & 0.70 & 1.54 &  8 \\
SHP2                &  23 & 1.30 & 2.84 & 16 \\
TNKS2               &  26 & 0.51 & 1.46 &  5 \\
TYK2                &  12 & 0.32 & 0.86 &  0 \\
\midrule
All proteins        & 275 & 0.60 & 1.89 & 69 \\
\bottomrule
\end{tabular*}
\begin{tablenotes}[flushleft]
\footnotesize
\item[a] Protein system; ``All proteins'' pools all matched transformations.
\item[b] Number of matched transformations.
\item[c] Median of $D$ [kcal/mol], where
$D = |\Delta\Delta G_{\mathrm{XP\text{-}ESP}}
-\Delta\Delta G_{\mathrm{AM1\text{-}BCC}}|$.
\item[d] 90th percentile of $D$ [kcal/mol].
\item[e] Number of transformations with $D > 1$ kcal/mol.
\end{tablenotes}
\end{threeparttable}
\endgroup
\end{table}

Fig.~\ref{fig:rbfe:difference}, shows the difference in $\Delta \Delta G$ computed with XP-ESP and AM1-BCC, for all transformations across the 14 protein-ligands systems. Tab.~\ref{tab:rbfe:difference} instead, reports the absolute median difference, the upper 90 percentile difference, and the number of transformations with a difference larger than 1 kcal/mol.
Across 275 transformations in 14 protein systems, the median absolute difference is 0.60 kcal/mol and the 90th percentile is 1.89 kcal/mol; 69 transformations (25.1\%) differ by more than 1 kcal/mol. The magnitude of this effect varies considerably between systems, from a median of 0.20 kcal/mol for JNK1 to 1.30 kcal/mol for SHP2. In the charged-ligand systems, 16 of 23 SHP2 transformations exceed 1 kcal/mol, compared with 3 of 24 for MCL1, indicating that sensitivity cannot be attributed to ligand charge alone. 
Moreover, the systems with larger difference spread tend to be those where the ranking shows large per-method variability, such as CDK8, HIF2$\alpha$, SHP2, and TNKS2. Systems where the difference distribution is narrow, on the other hand, tend to show similar ranking performance (HNE, JNK1) as to be expected.
These results show that the choice of charge assignment can materially alter calculated RBFEs, even though the method-to-method difference does not itself establish which prediction is more accurate. Given that XP-ESP was trained on neutral molecules, this sensitivity motivates further evaluation of electrostatic models designed to describe both neutral and charged ligands. 
\section{Conclusions}
In this work, a novel ESP-derived charge assignment method, XP-ESP, is proposed. These charges are suitable for MM force fields typically used together with MD simulation to improve BFE predictions of protein - ligand complexes with FEP. This model is based on the plain X-ESP method introduced in Ref.~\cite{hilfiker26} and indirectly takes into account charge polarization. This was accomplished by using ligand structures distorted by implicit water in model training. Explicitly derived polarization through condensed-phase DFT calculations was not done to provide a set of charges more suitable for both types of simulations required for FEP, \ie of the ligand in water and inside the binding pocket of the protein.

Across non-charged systems considered, relative performance of FEP with XP-ESP charges compared to commonly used AM1-BCC charges, in terms of affinity ranking, depended on the specific ligand series. Improvements were observed for proteins HIF2$\alpha$, P38 and PDE2, whereas for the other systems FEP with AM1-BCC performed better. 

Through analysis of two QUEDSol descriptors of each ligand, namely many-body dispersion energy and polarizability of the ligand together with a third descriptor that measures the ionicity of the the binding pocket, it was possible to derive a clear criterion to predict \textit{a priori} whether affinity ranking of a ligand series will benefit more from XP-ESP or from AM1-BCC.  This was achieved by training a linear SVM classifier using these three descriptors to separate the two regimes. In particular, we found that the distance from the plane separating these two regimes correlated closely with observed gains in BFE ranking within series. With the help of the SVM classifier it was also possible to understand that the weaker polarization induced by XP-ESP compared to AM1-BCC was particularly helpful to describe systems with ligands of higher capacity to interact with proteins through dispersion interactions, whereas AM1-BCC results were more advantageous for systems with stronger electrostatic ligand - protein interactions. 

\section*{Data Availability Statement}
The data underlying this study and the automatic charge selection script are openly available on GitHub at \href{https://github.com/mathilfiker/xp_esp.git}{this repository}. 

\begin{suppinfo}
Performance metrics on $\Delta G$ and $\Delta \Delta G$ for all 14 systems and $\Delta G$ parity plots, functional group analysis, class separation in the 3-D space, distance of TNKS2 neutral ligands from the hyperplane, error on predicted charges for the 14 systems. 

\end{suppinfo}

\section*{Competing interests}
The authors have no competing interests to declare that are relevant to the content of this article. 
\bibliography{achemso-demo}

\end{document}

\flushbottom
\maketitle

\section{Binding Free Energy Results}
\begingroup
\footnotesize
\setlength{\tabcolsep}{3.5pt}
\renewcommand{\arraystretch}{1.08}

% Centre the longtable within the text block on every page
\setlength{\LTleft}{\fill}
\setlength{\LTright}{\fill}

\sisetup{
  table-number-alignment = center,
  round-mode = places,
  round-precision = 2
}

\newcommand{\NA}{\multicolumn{1}{c}{N.A.}}

\begin{longtable}{@{}ll
S[table-format=1.2]
S[table-format=1.2]
S[table-format=-1.2]
S[table-format=-1.2]
S[table-format=-1.2]
S[table-format=-1.2]@{}}

\caption{Performance metrics for each target and method on reconstructed $\Delta G$. ``Mix'' refers to the $\Delta G$ one would obtain selecting the most accurate $\Delta \Delta G$ from each transformation. All values are reported to two decimal digits. The number in parenthesis refers to the number of ligands in each series. FEP+ values were taken from the Schr\"odinger public dataset~\cite{ross2023maximal}, except for PDE2, which were taken from the original crystal structure publication~\cite{perez2018predicting}.}
\label{tab:appC:dG}\\

\toprule
\textbf{Target} & \textbf{Method} &
{\textbf{MAE [kcal/mol]}} &
{\textbf{RMSE [kcal/mol]}} &
{$\mathbf{R^2}$} &
{$\mathbf{r}$} &
{$\bm{\rho}$} &
{$\bm{\tau}$} \\
\midrule
\endfirsthead

\multicolumn{8}{c}{\tablename~\thetable\ -- \textit{continued from previous page}} \\
\toprule
\textbf{Target} & \textbf{Method} &
{\textbf{MAE [kcal/mol]}} &
{\textbf{RMSE [kcal/mol]}} &
{$\mathbf{R^2}$} &
{$\mathbf{r}$} &
{$\bm{\rho}$} &
{$\bm{\tau}$} \\
\midrule
\endhead

\midrule
\multicolumn{8}{r}{\textit{Continued on next page}} \\
\endfoot

\bottomrule
\endlastfoot

\multirow{5}{*}{CDK2 (9)}
 & AM1-BCC      & 0.62 & 0.75 &  0.02 & 0.50 & 0.48 & 0.33 \\
 & X-ESP        & 1.11 & 1.25 & -1.71 & 0.33 & 0.25 & 0.17 \\
 & XP-ESP & 0.82 & 0.94 & -0.51 & 0.29 & 0.12 & 0.06 \\
 & Mix & 0.66 & 0.73 & 0.08 & 0.50 & 0.53 & 0.28 \\
 & FEP+         & 0.51 & 0.68 &  0.20 & 0.77 & 0.78 & 0.56 \\
\midrule

\multirow{5}{*}{CDK8 (30)}
 & AM1-BCC      & 1.18 & 1.44 & -0.15 & 0.60 & 0.61 & 0.44 \\
 & X-ESP        & 1.21 & 1.55 & -0.33 & 0.47 & 0.53 & 0.38 \\
 & XP-ESP & 1.24 & 1.49 & -0.23 & 0.50 & 0.46 & 0.34 \\
 & Mix & 0.69 & 1.02 & 0.43 & 0.68 & 0.71 & 0.56 \\
 & FEP+         & 0.92 & 1.13 &  0.01 & 0.71 & 0.74 & 0.52 \\
\midrule

\multirow{5}{*}{CMET (5)}
 & AM1-BCC      & 0.57 & 0.65 &  0.76 & 0.96 & 0.90 & 0.80 \\
 & X-ESP        & 0.78 & 1.04 &  0.39 & 0.88 & 1.00 & 1.00 \\
 & XP-ESP & 1.30 & 1.48 & -0.23 & 0.92 & 1.00 & 1.00 \\
 & Mix  & 0.27 & 0.28 & 0.96 & 0.98 & 0.90 & 0.80 \\
 & FEP+         & 0.68 & 0.74 &  0.70 & 0.89 & 1.00 & 1.00 \\
\midrule

\multirow{5}{*}{frag\_liga (11)}
 & AM1-BCC      & 1.02 & 1.14 & 0.60 & 0.95 & 0.93 & 0.82 \\
 & X-ESP        & 0.81 & 1.04 & 0.67 & 0.86 & 0.78 & 0.60 \\
 & XP-ESP & 1.33 & 1.63 & 0.19 & 0.89 & 0.84 & 0.67 \\
 & Mix & 0.72 & 0.88 & 0.76 & 0.97 & 0.92 & 0.78 \\ 
 & FEP+         & 0.46 & 0.62 & 0.88 & 0.97 & 0.92 & 0.78 \\
\midrule

\multirow{5}{*}{HIF2$\alpha$ (36)}
 & AM1-BCC      & 1.09 & 1.39 & -0.89 & 0.32 & 0.41 & 0.28 \\
 & X-ESP        & 1.01 & 1.25 & -0.54 & 0.43 & 0.54 & 0.40 \\
 & XP-ESP & 0.91 & 1.08 & -0.15 & 0.65 & 0.60 & 0.43 \\
 & Mix & 0.58 & 0.78 & 0.41 & 0.76 & 0.81 & 0.64 \\
 & FEP+         & 0.62 & 0.73 &  0.36 & 0.70 & 0.65 & 0.47 \\
\midrule

\multirow{4}{*}{HNE (16)}
 & AM1-BCC      & 0.79 & 0.97 & 0.41 & 0.91 & 0.92 & 0.79 \\
 & XP-ESP & 0.99 & 1.07 & 0.27 & 0.91 & 0.87 & 0.79 \\
 & Mix & 0.93 & 1.00 & 0.37 & 0.92 & 0.92 & 0.82 \\
 & FEP+         & 0.73 & 0.92 & 0.47 & 0.76 & 0.58 & 0.42 \\
\midrule

\multirow{5}{*}{JNK1 (18)}
 & AM1-BCC      & 0.47 & 0.61 & 0.42 & 0.81 & 0.84 & 0.70 \\
 & X-ESP & 0.73 & 0.94 & -0.37 & 0.82 & 0.74 & 0.54 \\
 & XP-ESP & 0.46 & 0.58 & 0.48 & 0.86 & 0.87 & 0.70 \\
 & Mix & 0.28 & 0.36 & 0.80 & 0.92 & 0.91 & 0.77 \\
 & FEP+         & 0.42 & 0.54 & 0.55 & 0.87 & 0.86 & 0.71 \\
\midrule

\multirow{4}{*}{MCL1 (25)}
 & AM1-BCC      & 1.69 & 2.06 & -2.25 & 0.82 & 0.85 & 0.65 \\
 & XP-ESP & 2.00 & 2.35 & -3.25 & 0.84 & 0.85 & 0.65 \\
 & Mix & 1.63 & 2.00 & -2.08 & 0.84 & 0.85 & 0.66 \\ 
 & FEP+         & 0.58 & 0.76 &  0.56 & 0.84 & 0.88 & 0.72 \\
\midrule

\multirow{5}{*}{P38 (28)}
 & AM1-BCC      & 0.86 & 1.12 & -0.34 & 0.43 & 0.45 & 0.31 \\
 & X-ESP        & 0.91 & 1.26 & -0.71 & 0.28 & 0.37 & 0.27 \\
 & XP-ESP & 0.77 & 1.02 & -0.11 & 0.51 & 0.55 & 0.38 \\
 & Mix & 0.63 & 0.88 & 0.17 & 0.55 & 0.55 & 0.43 \\
 & FEP+         & 0.60 & 0.77 &  0.34 & 0.66 & 0.69 & 0.51 \\
\midrule

\multirow{5}{*}{PDE2 (21)}
 & AM1-BCC      & 1.24 & 1.48 & -1.95 & -0.04 & -0.01 & -0.02 \\
 & X-ESP        & 1.84 & 2.29 & -6.02 &  0.23 &  0.16 &  0.08 \\
 & XP-ESP & 1.28 & 1.60 & -2.43 &  0.34 &  0.28 &  0.18 \\
 & Mix & 1.00 & 1.24 & -1.05 & 0.25 & 0.18 & 0.14 \\
 & FEP+         & 1.41 & \NA & \NA & \NA & \NA & \NA \\
\midrule

\multirow{5}{*}{PFKFB3 (30)}
 & AM1-BCC      & 0.57 & 0.69 &  0.57 & 0.78 & 0.78 & 0.60 \\
 & X-ESP        & 1.31 & 1.85 & -2.12 & 0.68 & 0.77 & 0.55 \\
 & XP-ESP & 1.00 & 1.32 & -0.58 & 0.64 & 0.74 & 0.55 \\
 & Mix & 0.49 & 0.61 & 0.66 & 0.96 & 0.96 & 0.85 \\
 & FEP+         & 0.67 & 0.87 &  0.32 & 0.78 & 0.80 & 0.62 \\
\midrule

\multirow{4}{*}{SHP2 (24)}
 & AM1-BCC      & 1.74 & 2.10 & -2.69 & 0.13 & 0.18 & 0.09 \\
 & XP-ESP & 1.82 & 2.14 & -2.85 & 0.35 & 0.33 & 0.25 \\
 & Mix & 1.08 & 1.30 & -0.41 & 0.66 & 0.64 & 0.48 \\
 & FEP+         & 0.96 & 1.15 & -0.10 & 0.69 & 0.71 & 0.52 \\
\midrule

\multirow{5}{*}{TNKS2 (27)}
 & AM1-BCC      & 0.86 & 1.06 & -0.10 & 0.59 & 0.47 & 0.35 \\
 & X-ESP & 2.37 & 3.02 & -7.91 & 0.04 & 0.11 & 0.07 \\
 & XP-ESP & 1.19 & 1.46 & -1.08 & 0.43 & 0.29 & 0.22 \\
 & Mix & 0.38 & 0.49 & 0.77 & 0.89 & 0.88 & 0.72 \\
 & FEP+         & 0.90 & 1.15 & -0.30 & 0.54 & 0.45 & 0.33 \\
\midrule

\multirow{5}{*}{TYK2 (13)}
 & AM1-BCC      & 0.53 & 0.60 & 0.66 & 0.81 & 0.84 & 0.69 \\
 & X-ESP        & 0.72 & 0.90 & 0.24 & 0.52 & 0.45 & 0.36 \\
 & XP-ESP & 0.57 & 0.64 & 0.61 & 0.78 & 0.71 & 0.56 \\
 & Mix & 0.45 & 0.53 & 0.73 & 0.88 & 0.91 & 0.79 \\
 & FEP+         & 0.35 & 0.45 & 0.81 & 0.91 & 0.91 & 0.79 \\

\end{longtable}
\endgroup
%
% ddG
\begingroup
\footnotesize
\setlength{\tabcolsep}{5pt}
\renewcommand{\arraystretch}{1.08}

% Centre the longtable within the text block on every page
\setlength{\LTleft}{\fill}
\setlength{\LTright}{\fill}

\sisetup{
  table-number-alignment = center,
  round-mode = places,
  round-precision = 2
}

\newcommand{\NA}{\multicolumn{1}{c}{N.A.}}

\begin{longtable}{@{}ll
  >{\raggedright\arraybackslash}p{0.28\linewidth}
  >{\raggedright\arraybackslash}p{0.28\linewidth}@{}}

\caption{Performance metrics for each target and method on $\Delta \Delta G$ prediction. All values are reported to two decimal places. The number in parenthesis refers to the number of ligands in each series. The 95\% confidence interval were provided by OpenFE's \texttt{Cinnabar} package, that performs 1,000 samples with replacement bootstrapping.}
\label{tab:SI:ddG}\\

\toprule
\textbf{Target} & \textbf{Method} &
{\textbf{MAE [kcal/mol]}} &
{\textbf{RMSE [kcal/mol]}} \\
\midrule
\endfirsthead

\multicolumn{4}{c}{\tablename~\thetable\ -- \textit{continued from previous page}} \\
\toprule
\textbf{Target} & \textbf{Method} &
{\textbf{MAE [kcal/mol]}} &
{\textbf{RMSE [kcal/mol]}} \\
\midrule
\endhead

\midrule
\multicolumn{4}{r}{\textit{Continued on next page}} \\
\endfoot

\bottomrule
\endlastfoot

\multirow{3}{*}{CDK2 (8)}
 & AM1-BCC      & 0.88 [95\%: 0.57, 1.21] & 0.99 [95\%: 0.61, 1.28] \\
 & X-ESP        & 1.58 [95\%: 1.09, 2.08] & 1.73 [95\%: 1.21, 2.15] \\
 & XP-ESP & 1.03 [95\%: 0.48, 1.68] & 1.33 [95\%: 0.59, 1.68] \\
\midrule

\multirow{3}{*}{CDK8 (29)}
 & AM1-BCC      & 1.22 [95\%: 0.86, 1.69] & 1.67 [95\%: 1.09, 2.28] \\
 & X-ESP        & 1.31 [95\%: 0.94, 1.69] & 1.68 [95\%: 1.20, 2.15] \\
 & XP-ESP & 1.32 [95\%: 0.97, 1.73] & 1.68 [95\%: 1.24, 2.13] \\
\midrule

\multirow{3}{*}{CMET (4)}
 & AM1-BCC      & 0.61 [95\%: 0.23, 0.98] & 0.73 [95\%: 0.34, 1.02] \\
 & X-ESP        & 1.21 [95\%: 0.65, 2.01] & 1.42 [95\%: 0.65, 2.16] \\
 & XP-ESP & 1.45 [95\%: 0.39, 2.77] & 1.93 [95\%: 0.51, 3.02] \\
\midrule

\multirow{3}{*}{frag\_liga (10)}
 & AM1-BCC      & 0.66 [95\%: 0.38, 0.97] & 0.81 [95\%: 0.49, 1.08] \\
 & X-ESP        & 1.12 [95\%: 0.60, 1.66] & 1.44 [95\%: 0.88, 1.96] \\
 & XP-ESP & 1.65 [95\%: 1.07, 2.54] & 2.04 [95\%: 1.08, 3.05] \\
\midrule

\multirow{3}{*}{HIF2$\alpha$ (35)}
 & AM1-BCC      & 1.13 [95\%: 0.83, 1.50] & 1.54 [95\%: 1.04, 2.08] \\
 & X-ESP        & 1.02 [95\%: 0.78, 1.27] & 1.28 [95\%: 0.99, 1.60] \\
 & XP-ESP & 0.96 [95\%: 0.66, 1.32] & 1.36 [95\%: 0.88, 1.85] \\
\midrule

\multirow{2}{*}{HNE (11)}
 & AM1-BCC      & 0.91 [95\%: 0.53, 1.29] & 1.11 [95\%: 0.70, 1.42] \\
 & XP-ESP & 0.60 [95\%: 0.30, 0.90] & 0.77 [95\%: 0.44, 1.03] \\
\midrule

\multirow{2}{*}{JNK1 (17)}
 & AM1-BCC      & 0.43 [95\%: 0.29, 0.58] & 0.53 [95\%: 0.38, 0.65] \\
 & XP-ESP & 0.47 [95\%: 0.35, 0.60] & 0.54 [95\%: 0.41, 0.67] \\
\midrule

\multirow{2}{*}{MCL1 (24)}
 & AM1-BCC      & 1.60 [95\%: 1.16, 2.05] & 1.95 [95\%: 1.52, 2.33] \\
 & XP-ESP & 1.88 [95\%: 1.41, 2.33] & 2.23 [95\%: 1.74, 2.69] \\
\midrule

\multirow{3}{*}{P38 (27)}
 & AM1-BCC      & 1.31 [95\%: 0.95, 1.73] & 1.69 [95\%: 1.16, 2.23] \\
 & X-ESP        & 1.27 [95\%: 0.86, 1.70] & 1.68 [95\%: 1.23, 2.11] \\
 & XP-ESP & 1.37 [95\%: 1.06, 1.72] & 1.62 [95\%: 1.27, 1.95] \\
\midrule

\multirow{3}{*}{PDE2 (20)}
 & AM1-BCC      & 1.13 [95\%: 0.80, 1.48] & 1.37 [95\%: 1.04, 1.66] \\
 & X-ESP        & 1.98 [95\%: 1.28, 2.86] & 2.66 [95\%: 1.66, 3.71] \\
 & XP-ESP & 1.66 [95\%: 1.13, 2.17] & 2.06 [95\%: 1.49, 2.64] \\
\midrule

\multirow{3}{*}{PFKFB3 (29)}
 & AM1-BCC      & 0.58 [95\%: 0.44, 0.72] & 0.71 [95\%: 0.55, 0.85] \\
 & X-ESP        & 1.53 [95\%: 1.14, 1.95] & 1.88 [95\%: 1.47, 2.31] \\
 & XP-ESP & 0.87 [95\%: 0.59, 1.23] & 1.20 [95\%: 0.73, 1.66] \\
\midrule

\multirow{2}{*}{SHP2 (23)}
 & AM1-BCC      & 1.26 [95\%: 0.91, 1.61] & 1.56 [95\%: 1.13, 1.96] \\
 & XP-ESP & 1.80 [95\%: 1.30, 2.31] & 2.19 [95\%: 1.55, 2.76] \\
\midrule

\multirow{2}{*}{TNKS2 (26)}
 & AM1-BCC      & 0.78 [95\%: 0.59, 0.96] & 0.92 [95\%: 0.72, 1.09] \\
 & XP-ESP & 0.95 [95\%: 0.68, 1.24] & 1.20 [95\%: 0.92, 1.49] \\
\midrule

\multirow{3}{*}{TYK2 (12)}
 & AM1-BCC      & 0.51 [95\%: 0.28, 0.77] & 0.68 [95\%: 0.37, 0.97] \\
 & X-ESP        & 0.61 [95\%: 0.37, 0.88] & 0.77 [95\%: 0.43, 1.09] \\
 & XP-ESP & 0.61 [95\%: 0.33, 0.93] & 0.81 [95\%: 0.44, 1.16] \\

\end{longtable}
\endgroup
\begin{figure}[h!]
 \centering
 \includegraphics[width=1.0\linewidth]{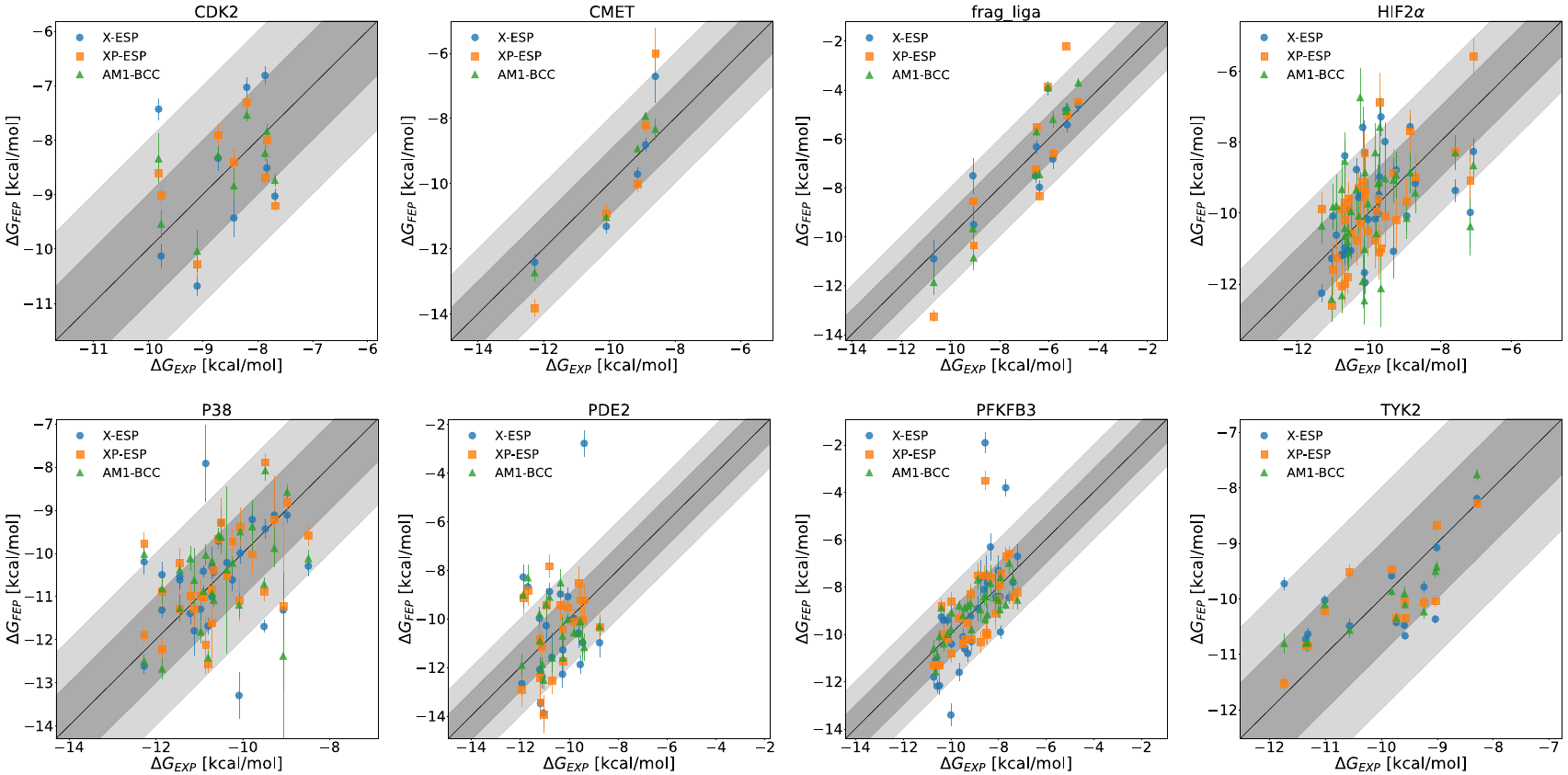}
 \caption{$\Delta G$ computed with FEP against experimental values for X-ESP, XP-ESP, and AM1-BCC, for the eight neutral systems of the first selection.
 }
 \label{fig:SI:parityneutral}
 \end{figure}
\begin{figure}[h!]
 \centering
 \includegraphics[width=1.0\linewidth]{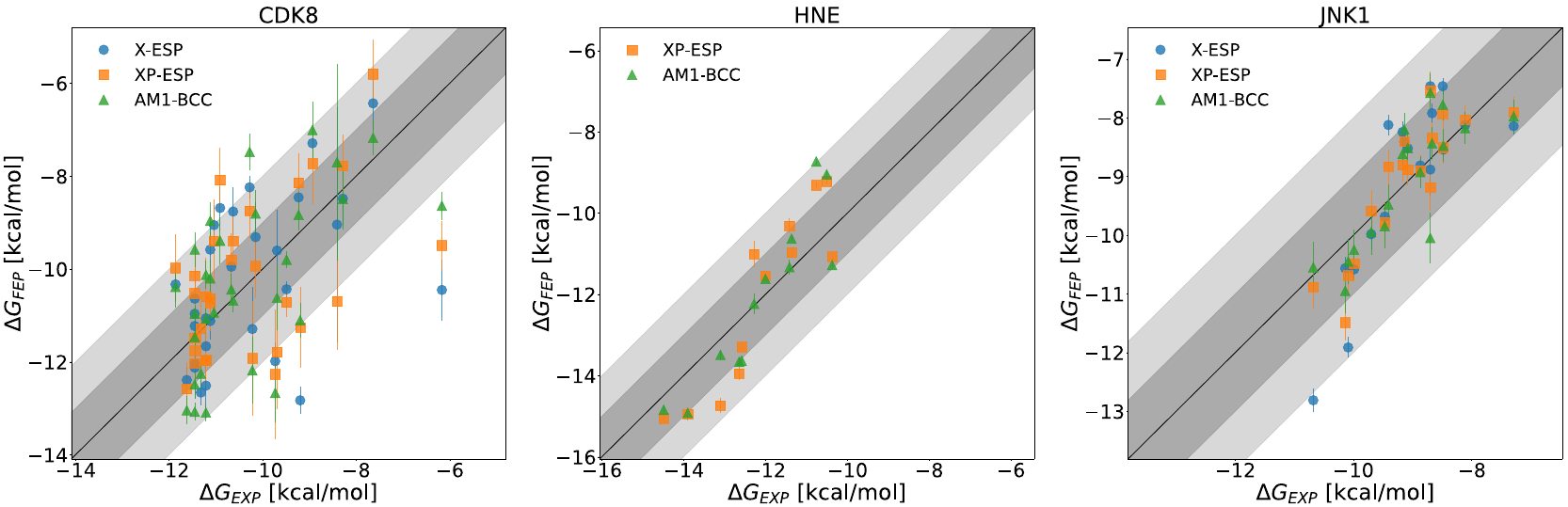}
 \caption{$\Delta G$ computed with FEP against experimental values for XP-ESP and AM1-BCC, for the three neutral systems used as validation of the selection rule.
 }
 \label{fig:SI:parityvalid}
 \end{figure}
\begin{figure}[h!]
 \centering
 \includegraphics[width=1.0\linewidth]{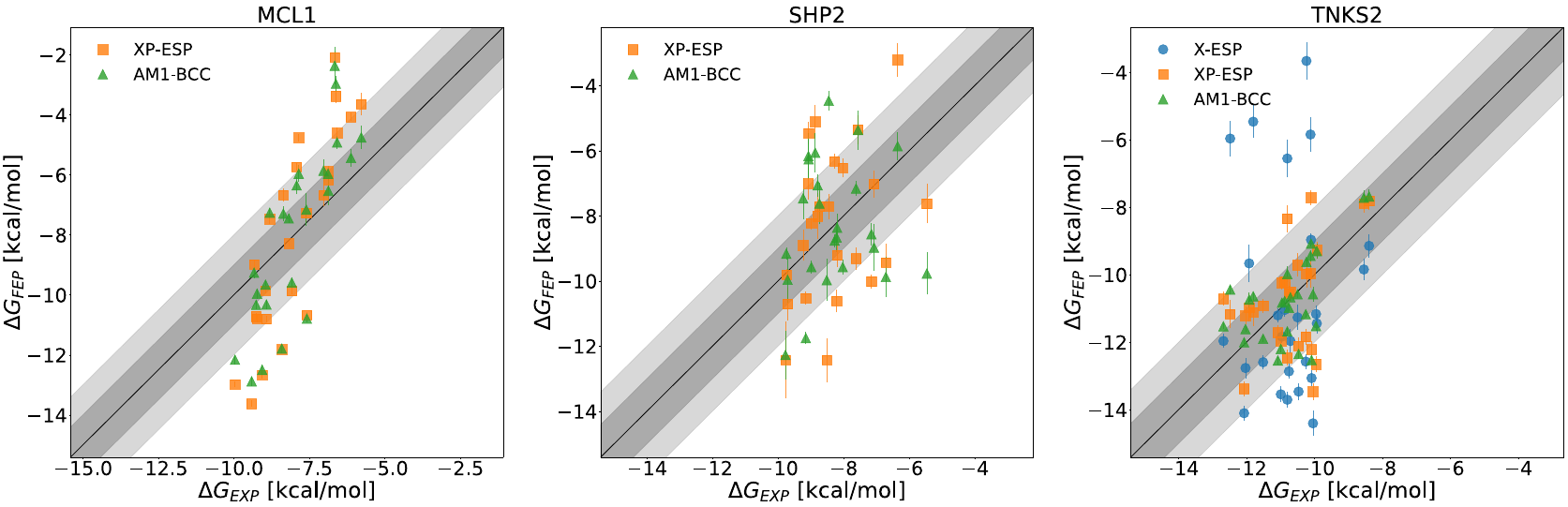}
 \caption{$\Delta G$ computed with FEP against experimental values for XP-ESP and AM1-BCC, for the charged systems.
 }
 \label{fig:SI:paritychgd}
 \end{figure}
\clearpage
\section{Chemical Composition Analysis}
We first tried to find differences in chemical composition between ligands for which XP-ESP ensure better ranking and those where AM1-BCC does. To this end, we divided ligand series in two classes, as discussed in the main text: class 0 (better described with XP-ESP, 85 ligands), and class 1 (better described with AM1-BCC, 63 ligands). We then looked for functional groups significantly expressed in either class. We considered functional groups commonly found in drug-like molecules: carboxylic acids, esters, amides, alcohols, phenols, primary, secondary, and tertiary amines, nitriles, sulfonamides, sulfones, sulfoxides, ethers, ketones, aldehydes, thiols, and tetrazoles. We also included halogen atoms and methyl groups. Each feature was defined by a SMARTS pattern and identified in each ligand using RDKit substructure matching. We assessed the overall difference in functional-group profiles using a chi-square statistic and 10,000 molecule-level permutations of the class labels. For individual groups, we compared prevalence using two-sided Fisher’s exact tests and applied the Benjamini–Hochberg procedure to control the false discovery rate; groups with an adjusted p-value below 0.05 were considered significant.
\begin{table}[htbp]
\centering
\small
\setlength{\tabcolsep}{4pt}
\caption{Functional groups differing between the ligand classes.
Entries for each class give the number of ligands containing the group and its prevalence. Odds ratios (ORs) compare class 0 with class 1;
$p$-values are from two-sided Fisher's exact tests, and $q$-values
are Benjamini--Hochberg-adjusted $p$-values. Only groups with
$q < 0.05$ are shown.}
\label{tab:functional_group_enrichment}
\begin{tabular}{lccrrr}
\hline
Functional group & Class 0 ($n=85$) & Class 1 ($n=63$)
                 & OR & $p$ & $q$ \\
\hline
Ether           & 85 (100.0\%) & 17 (27.0\%) & $\infty$ & $2.1\times10^{-24}$ & $2.9\times10^{-23}$ \\
Halogen         & 74 (87.1\%)  & 24 (38.1\%) & 10.93    & $5.9\times10^{-10}$ & $4.1\times10^{-9}$  \\
Alcohol         & 37 (43.5\%)  &  4 (6.3\%)  & 11.37    & $2.4\times10^{-7}$  & $1.1\times10^{-6}$  \\
Amide           &  1 (1.2\%)   & 17 (27.0\%) & 0.03     & $1.4\times10^{-6}$  & $5.0\times10^{-6}$  \\
Nitrile         & 26 (30.6\%)  &  2 (3.2\%)  & 13.44    & $1.1\times10^{-5}$  & $3.1\times10^{-5}$  \\
Tertiary amine  & 21 (24.7\%)  &  1 (1.6\%)  & 20.34    & $3.7\times10^{-5}$  & $8.6\times10^{-5}$  \\
Secondary amine & 28 (32.9\%)  & 41 (65.1\%) & 0.26     & $1.3\times10^{-4}$  & $2.5\times10^{-4}$  \\
\hline
\end{tabular}
\end{table}
As reported in Table~\ref{tab:functional_group_enrichment}, seven groups were found significantly enriched in either class. Ether, Halogen, Alcohol, Nitrile, and Tertiary amine resulted more represented in Class 0, while Amide and Secondary amine in Class 1. 
The grouping by class, however, does not account for the distribution of the groups within targets. When the prevalence of groups within series is considered, only Ether remains undoubtedly overrepresented in class 0, where it is present in all 85 ligands. Nevertheless, its presence cannot be considered a discriminator as all nine ligands in CDK2 (Class 1) have at least an Ether group. The eight remaining Class-1 ligand with Ether are in PFKFB3 (seven) and fra\_liga (one).   
For all the other groups, the enrichment can be ascribed to specific series, rather than to a homogeneous distribution within the class. Halogen was present in all HIF2$\alpha$ ligands and in 27 over 28 ligands in P38. However, it was found in only half of PDE2 ligands (11 over 21). On the other hand, TYK2 and frag\_liga--both Class-1 systems--have many Halogen atoms (13 over 13, and 7 over 9, respectively). Similar arguments hold for all remaining groups: Alcohol enrichment can be ascribed to HIF2$\alpha$ (29 ligands over the 37 in the whole Class 0), Amide to TYK2 (13 ligands over the 17 in Class 1), Nitrile to HIF2$\alpha$ again (25 over 26), Tertiary amine to PDE2 (21 over 21), and Secondary amine to PFKFB3 and CDK2 (30 and 9 over 41, respectively). 

In conclusion, we could not find any chemical composition shared by ligand series in the same class, except for Ether (Class 0). Ligands composition alone, therefore, cannot describe the performance difference between charge methods. This finding justifies the use of QUEDSol's electronic descriptors discussed in the main text.
\clearpage
\section{QUEDSol Analysis of Ligands}
We recently proposed QUEDSol (Quantum Electronic Descriptors in Solution)~\cite{hilfiker2026vacuum} to rapidly generate ensemble-averaged electronic properties at a high level of DFT theory (PBE0 + MBD) in implicit water. From an input, gas-phase structure, QUEDSol generates up to 200 conformations with RDKit~\cite{greg_landrum_2023_8254217}. For each conformation, appropriately trained equivariant neural networks predict solvated values of relevant electronic properties. Such properties are the many-body dispersion energy $E_{MBD}$, the atomization energy $E_{at}$, the HOMO-LUMO gap energy $E_{GAP}$, the magnitude of dipole moment $\mu$, and the isotropic polarizability $\alpha$. On top of the absolute values, QUEDSol predicts also the variation upon solvation ($\Delta$) for each property. The values are then averaged across conformations to return a single value representative of the property in a condensed-phase environment. The set of predicted descriptors is enriched with structure-related descriptors such as the molecular mass, the gyration radius, the solvent accessible surface area (SASA), the number of rotatable bonds, and the number of conformers RDKit generated successfully. Finally, also the water-octanol partition coefficient (logP) and the number of Hydrogen bonds donors and acceptors are considered.

\begin{figure}[h!]
 \centering
 \includegraphics[width=1.0\linewidth]{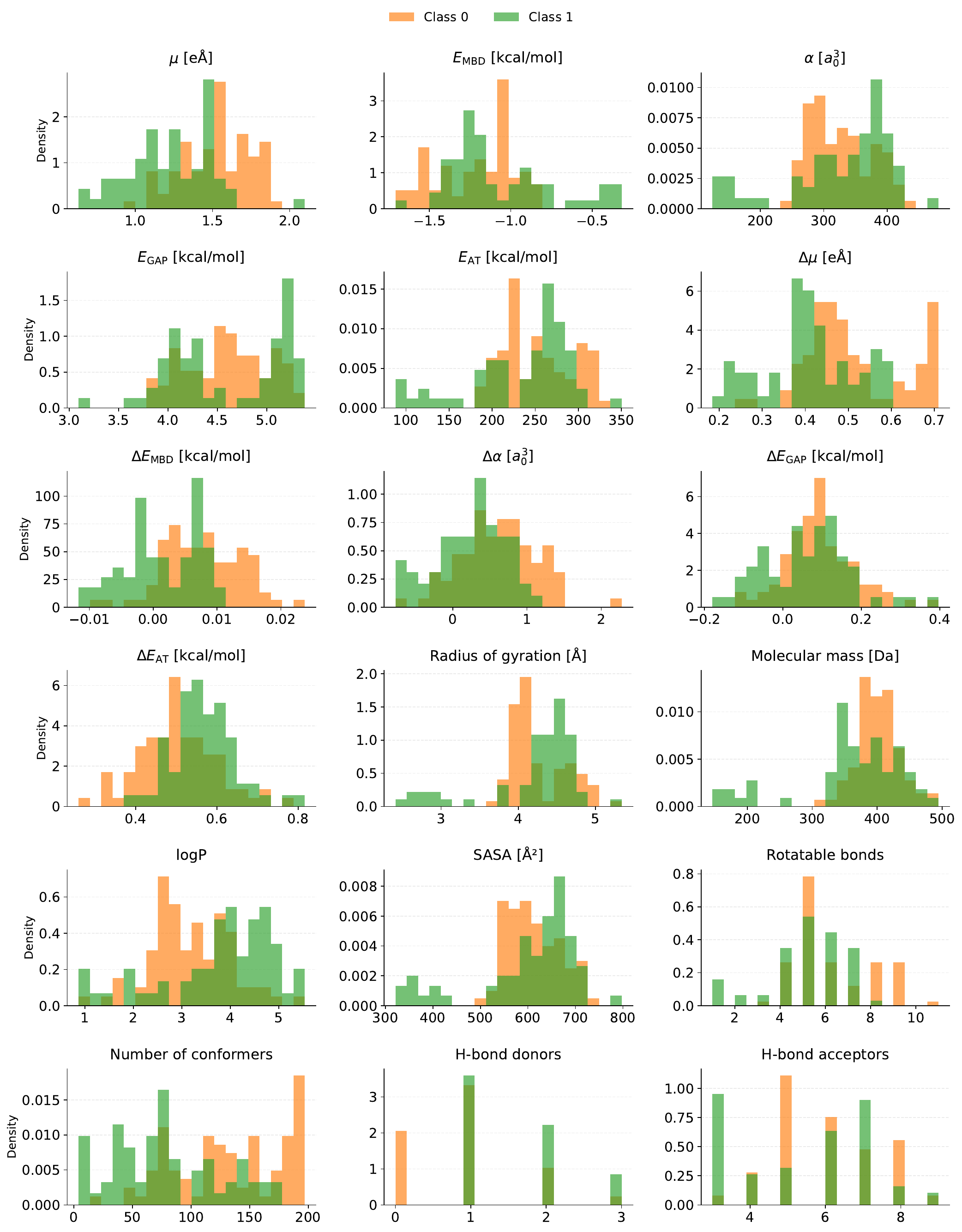}
 \caption{Distribution of the different QUEDSol descriptors across class 0 and 1. Despite Some differences in distribution, a clear criterion for selecting the best charge assignment on solely ligand descriptors was not obtainable. 
 }
 \label{fig:SI:dist}
 \end{figure}

\begin{figure}[h!]
 \centering
 \includegraphics[width=1.0\linewidth]{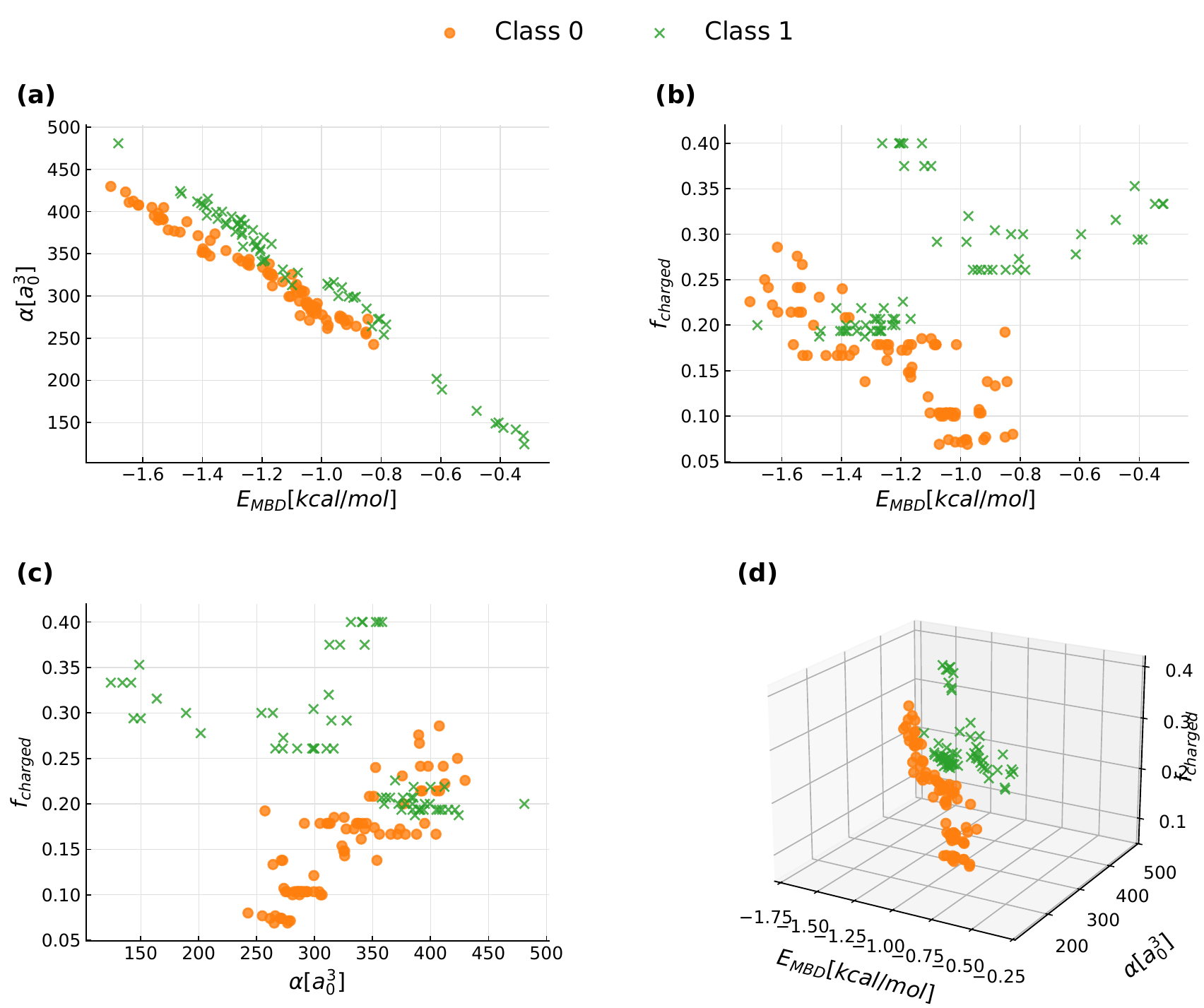}
 \caption{Separation of Class 0 and Class 1 in the ($E_{MBD}$, $\alpha$, $f_{charged}$) feature space. Panels (a–c) show the pairwise projections of the three features; panel (d) shows their three-dimensional distribution. Class 0 (orange circles) and Class 1 (green crosses) occupy distinct regions of this feature space.
 }
 \label{fig:SI:separation}
 \end{figure}

We first looked for differences in the distribution of individual QUEDSol descriptors across the two classes, as shown in Fig.~\ref{fig:SI:dist}. Although some general trends were observable--Class 0 tend systems tend to show larger $\mu$, $E_{MBD}$, molecular mass, and number of conformers--it was not enough to derive a clear classification criterion. As a consequence, we decided to take into account also the ionicity of the binding pocket. As shown in Fig.~\ref{fig:SI:separation}, the two classes are partially separated in the ($E_{MBD}$, $\alpha$) space and adding a third dimension corresponding to the fraction of charged residues in the binding pocket, enables a distinct separation between the two classes.
\clearpage
\section{TNKS2 Neutral Ligands}
\begin{figure}[h!]
 \centering
 \includegraphics[width=1.0\linewidth]{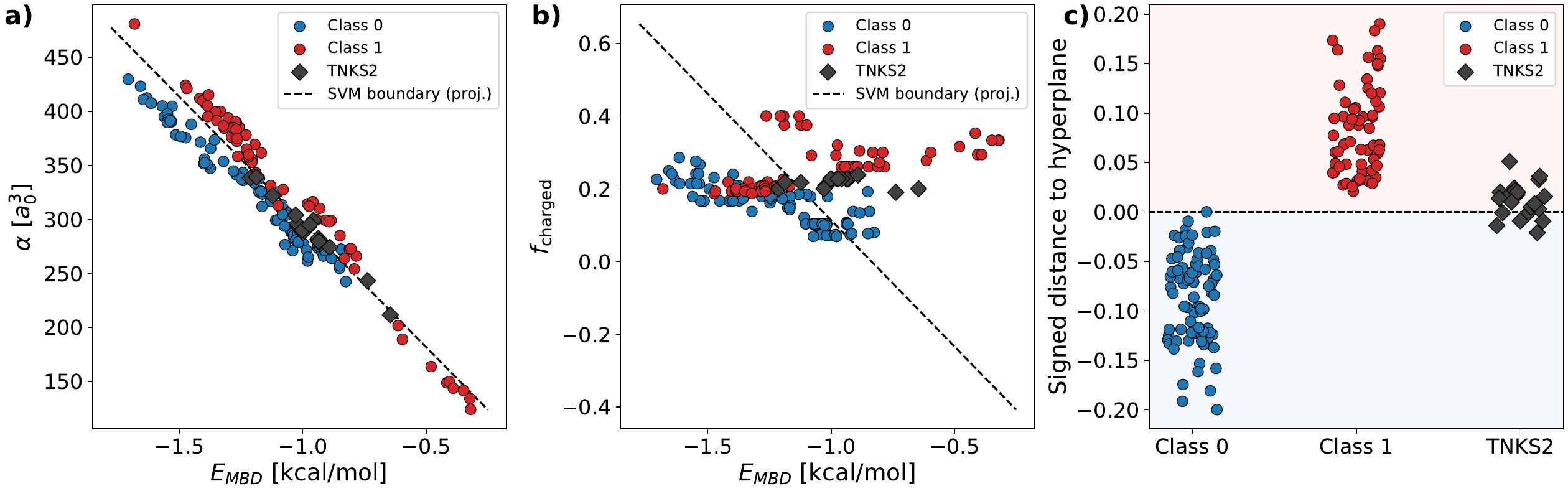}
 \caption{Projection of TNKS2 neutral ligands on the separating plane. 15 out of its 21 neutral ligands lie above the plane, partially explaining the worse estimates XP-ESP produces on these compounds.
 }
 \label{fig:SI:tnks2}
 \end{figure}
\clearpage
\section{Charges on Selected Ligand Systems}
\label{app:C:chgs}
{\small
\setlength{\tabcolsep}{7pt}
\setlength{\LTleft}{\fill}
\setlength{\LTright}{\fill}

\begin{longtable}{llrrrr}
\caption{Deviation of assigned charges from PBE0-computed ESP charges, measured as mean absolute error (MAE) and root mean squared error (RMSE) in units of elementary charge \si{e}.}
\label{tab:SI:chgs} \\

\toprule
\textbf{System} & \textbf{Method} &
\textbf{Avg.\ MAE} & \textbf{Avg.\ RMSE} &
\textbf{Max.\ MAE} & \textbf{Max.\ RMSE} \\
\midrule
\endfirsthead

\caption[]{Deviation of assigned charges from PBE0-computed ESP charges (continued).} \\
\toprule
\textbf{System} & \textbf{Method} &
\textbf{Avg.\ MAE} & \textbf{Avg.\ RMSE} &
\textbf{Max.\ MAE} & \textbf{Max.\ RMSE} \\
\midrule
\endhead

\midrule
\multicolumn{6}{r}{\textit{Continued on the next page}} \\
\endfoot

\bottomrule
\endlastfoot

\multirow{3}{*}{CDK2}
 & AM1-BCC      & 0.0925 & 0.1316 & 0.1182 & 0.1770 \\
 & X-ESP        & 0.0516 & 0.0801 & 0.0616 & 0.1032 \\
 & XP-ESP  & 0.0472 & 0.0715 & 0.0538 & 0.0917 \\
\midrule

\multirow{3}{*}{CMET}
 & AM1-BCC      & 0.1494 & 0.2150 & 0.1620 & 0.2268 \\
 & X-ESP        & 0.0422 & 0.0621 & 0.0500 & 0.0766 \\
 & XP-ESP  & 0.0444 & 0.0623 & 0.0505 & 0.0724 \\
\midrule

\multirow{3}{*}{frag\_liga}
 & AM1-BCC      & 0.1284 & 0.1785 & 0.1560 & 0.2411 \\
 & X-ESP        & 0.0795 & 0.1112 & 0.1246 & 0.1813 \\
 & XP-ESP  & 0.0786 & 0.1084 & 0.1171 & 0.1817 \\
\midrule

\multirow{3}{*}{HIF2$\alpha$}
 & AM1-BCC      & 0.1302 & 0.1860 & 0.1635 & 0.2385 \\
 & X-ESP        & 0.0512 & 0.0737 & 0.0727 & 0.1079 \\
 & XP-ESP  & 0.0441 & 0.0685 & 0.0616 & 0.1008 \\
\midrule

\multirow{3}{*}{MCL1}
 & AM1-BCC      & 0.1105 & 0.1666 & 0.1382 & 0.2098 \\
 & X-ESP        & 0.0681 & 0.1126 & 0.0898 & 0.1329 \\
 & XP-ESP  & 0.0637 & 0.0915 & 0.0808 & 0.1116 \\
\midrule

\multirow{3}{*}{P38}
 & AM1-BCC      & 0.1146 & 0.1557 & 0.1686 & 0.2450 \\
 & X-ESP        & 0.0462 & 0.0735 & 0.0897 & 0.1649 \\
 & XP-ESP  & 0.0475 & 0.0724 & 0.0943 & 0.1656 \\
\midrule

\multirow{3}{*}{PDE2}
 & AM1-BCC      & 0.1250 & 0.1799 & 0.1431 & 0.2105 \\
 & X-ESP        & 0.0606 & 0.1004 & 0.0786 & 0.1180 \\
 & XP-ESP  & 0.0568 & 0.0880 & 0.0777 & 0.1083 \\
\midrule

\multirow{3}{*}{PFKFB3}
 & AM1-BCC      & 0.1480 & 0.2015 & 0.1949 & 0.2617 \\
 & X-ESP        & 0.0688 & 0.1077 & 0.0824 & 0.1296 \\
 & XP-ESP  & 0.0671 & 0.1057 & 0.0784 & 0.1245 \\
\midrule

\multirow{3}{*}{SHP2}
 & AM1-BCC      & 0.1066 & 0.1622 & 0.1538 & 0.2276 \\
 & X-ESP        & 0.4721 & 1.4908 & 2.0980 & 5.7150 \\
 & XP-ESP  & 0.0802 & 0.1368 & 0.1079 & 0.1717 \\
\midrule

\multirow{3}{*}{TYK2}
 & AM1-BCC      & 0.1595 & 0.2363 & 0.1836 & 0.2634 \\
 & X-ESP        & 0.0699 & 0.1003 & 0.0871 & 0.1267 \\
 & XP-ESP  & 0.0668 & 0.1023 & 0.0826 & 0.1261 \\

\end{longtable}
}

\bibliography{achemso-demo}